\documentclass[a4paper,11pt]{article}
\usepackage{jcappub}

\usepackage{enumitem}
\usepackage{siunitx}
\usepackage{comment}
\usepackage{float}
\usepackage{multirow}
\usepackage[normalem]{ulem}
\usepackage{makecell}
\usepackage{graphicx}
\DeclareSIUnit \parsec {pc}
\usepackage[dvipsnames]{xcolor}

\title{\boldmath Post-Inflationary Solitons: Profiles and Properties}

\author{Chiara Testini}
\author{and Richard Easther}
\affiliation{\textit{Department of Physics, University of Auckland, Private Bag 92019, Auckland, New Zealand}}

\emailAdd{chiara.testini@auckland.ac.nz}
\emailAdd{r.easther@auckland.ac.nz}

\abstract{
Many inflationary scenarios are followed by a matter-dominated epoch in which the inflaton oscillates about its minimum.  This phase can support local gravitational collapse and the formation of inflaton halos with central solitons or ``inflaton stars''.  This  is initially well-described by the Schrödinger-Poisson equation but we show that the self-interactions, which are necessarily part of any viable inflationary model, can easily come to control the soliton dynamics.  The solitons depend critically on the sign of the quartic term in the inflaton potential (assuming an even function) -- in the positive case solitons grow more quickly but become unstable above some critical mass when it is negative. The soliton properties in representative models  are correlated with the inflationary gravitational wave background amplitude and we speculate about the implications of these results for primordial black hole formation and gravitational wave production late in the post-inflationary phase. 
}

\begin{document}
\maketitle
\flushbottom

\section{Introduction}
\label{sec: intro}

Inflation \cite{Guth:1980zm, Kolb:1981hk, Linde:1981mu, Linde:1990flp, Liddle:2000cg, Riotto:2002yw, Bernardeau:2003nx, Bartolo:2004if, Linde:2007fr, Lyth:2009imm, Baumann:2009ds} can set the initial conditions for a homogeneous, isotropic and flat Friedmann–Lemaître–Robertson–Walker (FLRW) Big Bang. Once the characteristic accelerated growth completes the energy density of the inflaton field must eventually become radiation through a process loosely known as \textit{reheating} \cite{Kofman:1994rk, Shtanov:1994ce, Lozanov:2017hjm}. This phase begins with the inflaton field oscillating around the minimum of its potential $V(\phi)$. If this has the form $\sim m^2\phi^2$, the energy density associated with these coherent (classical) oscillations evolves like non-relativistic matter \cite{Turner:1983he}. This effective matter-dominated epoch can be prolonged, since the lower bound on the energy density at thermalization is far below typical inflationary scales. During this period small primordial density fluctuations grow and can collapse into compact, virialized structures on sub-horizon scales \cite{Bassett:2000ha, Easther:2010mr, Jedamzik:2010dq, Niemeyer:2019gab, Eggemeier:2020zeg, Eggemeier:2021smj, Eggemeier:2023nyu, Ballesteros:2024hhq}.

Gravitational collapse in the post-inflationary universe closely resembles  structure formation with ultralight (or ``fuzzy'') dark matter (ULDM)  in the late-time universe \cite{Preskill:1982cy, Abbott:1982af, Hu:2000ke, Lesgourgues:2002hk, Suarez:2013iw, Schive:2014hza, Marsh:2015wka, Hui:2016ltb, Ferreira:2020fam}. On scales much larger than the de Broglie wavelength, $\lambda_{\rm dB}$, gravitational collapse proceeds through Jeans instability, as with cold dark matter (CDM). However, on scales comparable to $\lambda_{\rm dB}$ wave interference supports the formation of gravitationally bound, localised field configurations that can be interpreted as Bose–Einstein condensates described by a wavefunction. These objects, situated at the centres of halos, are referred to as \textit{solitons} \cite{Lee:1991ax}. In its simplest form, ULDM is governed by the Schrödinger–Poisson equations \cite{Ruffini:1969qy, Widrow:1993qq, Ferreira:2020fam, Paredes:2015wga, Hui:2016ltb} and in this limit a well-known scaling symmetry connects the central amplitude of the soliton wavefunction, its mass and its radius: larger central values result in more massive objects confined within smaller radii. 

The effects of self-interactions (or ``nonlinearities") have been widely explored in the context of ULDM, primarily with a purely quartic contribution \cite{Guzman:2006yc, Chavanis:2011zi, Chavanis:2011zm, Suarez:2015fga, Suarez:2016eez, Niemeyer:2019aqm, Chen:2020cef, Dawoodbhoy:2021beb, Shapiro:2021hjp, Nikolaieva:2021owc, Salehian:2021khb, Chakrabarti:2022owq, Glennon:2022huu, Mirasola:2024pmw,  Painter:2024rnc}. This paper looks at the impact of self-couplings on the solitons that could form during a post-inflationary matter-dominated era. Given that a purely quadratic inflaton potential is inconsistent with observations \cite{Planck:2018jri, Planck:2018vyg, BICEP:2021xfz}, any viable single-field inflationary potential necessarily adds nonlinear self-interactions to the Schr\"{o}dinger-Poisson phase. The soliton amplitude is governed by the core-halo relationship, which was derived in the context of ULDM \cite{Schive:2014hza, Schwabe:2016rze, Blum:2025aaa} and then mapped to inflationary halos \cite{Niemeyer:2019gab}. Since typical halos grow over time, the central density -- and thus the wavefunction amplitude -- of their solitons likewise increases. 

The qualitative expectation is thus that the post-inflationary solitons will be initially well-described by the Schr\"{o}dinger-Poisson limit but with nonlinear terms which grow in importance over time. To make this quantitative, we begin by mapping the lowest order interaction term in Klein-Gordon potential into the non-relativistic regime, along with the Poisson term. We focus on two models, KKLT inflation \cite{Kachru:2003aw, Kachru:2003sx, Lorenz:2007ze, Martin:2013tda} and on an extension which we call the ``quartic plateau", constructed to highlight the importance of the sign of the quartic term. We show that with realistic parameter values both models yield a phase in which the gravitational and field dynamics remain non-relativistic but the interaction terms are important. Consequently, our analysis will include only the first interaction term, which is 4-th order in the inflaton potential and yields the Gross–Pitaevskii–Poisson equations.

The range of scales in which the Gross-Pitaevskii-Poisson equation is needed to describe the dynamics, from the onset of nonlinearity to the breakdown of the non-relativistic limit, is more pronounced in models where the inflationary gravitational wave background amplitude is smaller. This is an interesting limit for model-builders and represents an unrecognised coupling between the inflationary and post-inflationary dynamics. Importantly, the interaction terms for our two models have opposite signs; negative and aligned with the gravitational term for KKLT and positive and repulsive for the modified case. A key consequence of this is that large amplitude solitons are stable following quartic plateau inflation but eventually become unstable in the wake of KKLT inflation. 

More broadly, we learn that nonlinear field interactions are likely to be important during a lengthy post-inflationary matter-dominated phase and that the resulting effects can differ dramatically between models with similar inflationary dynamics. Such a phase can generate a gravitational wave background \cite{Eggemeier:2022gyo}, so there is clear scope for these differences to be observationally relevant. We also note a simplifying assumption: that this ignores the role oscillons. Both models are likely to undergo resonance, but the KKLT model (with its negative quartic term) is more likely to support oscillons \cite{Amin:2011hj,Lozanov:2016hid,Lozanov:2017hjm}. These may not directly effect the soliton dynamics, as solitons are larger than oscillons and form gravitationally, rather than due to nonlinear Klein-Gordon dynamics. However, the full sequence of events would need to be accounted for when making detailed predictions for the gravitational wave background and, with or without oscillons, resonance speeds the onset of gravitational collapse \cite{Eggemeier:2023nyu}.

On a technical note, with small self-couplings the soliton profiles are easily obtained with the shooting method and this remains the case with large negative couplings. However, for positive couplings at high central densities, variations as small as $10^{-20}$ in the initial guess for the second derivative at the origin lead to dramatically different solutions. In this regime, we turn to a global minimisation algorithm to find the profiles. We evolve the resulting solitons numerically with small perturbations as a heuristic test of their stability -- they are stable with a positive coupling, but unstable when it is negative.  

The antecedents for this work draw on both early and late universe cosmology. The possibility of post-inflationary structure formation is discussed from the perspective of a breakdown in perturbation theory \cite{Easther:2010mr,Jedamzik:2010dq} that yields a phase described by the Schr\"{o}dinger-Poisson equation \cite{Musoke:2019ima}. This era is dual to the growth of structure in a ULDM universe \cite{Niemeyer:2019gab,Eggemeier:2020zeg,Eggemeier:2021smj,Eggemeier:2023nyu,Padilla:2021zgm,Hidalgo:2022yed} and nonlinear corrections to simple ULDM solitons have been widely consider in the context of late-time cosmology \cite{Guzman:2006yc, Chavanis:2011zi, Chavanis:2011zm, Suarez:2015fga, Suarez:2016eez, Niemeyer:2019aqm, Chen:2020cef, Dawoodbhoy:2021beb, Shapiro:2021hjp, Nikolaieva:2021owc, Salehian:2021khb, Chakrabarti:2022owq, Glennon:2022huu, Mirasola:2024pmw,  Painter:2024rnc}, as noted above. Finally, Amin and Mocz \cite{Amin:2019ums} consider a scenario where soliton formation itself is driven by nonlinear interactions, which differs from the slower growth in the centres of inflaton halos anticipated here. 

The structure of this paper is as follows. In Section \ref{sec: SP generalization}, we introduce the inflationary potentials, the corresponding Gross–Pitaevskii–Poisson system and derive the range in which we can trust our Newtonian treatment. Section \ref{sec: numerical methods} summarizes the standard shooting method derivation of ground-state solutions and our alternative global minimization (relaxation) scheme. The core results are presented in Section \ref{sec: results} with a discussion in Section \ref{conclusion}.


\section{Inflation, Klein-Gordon and  Gross-Pitaevskii-Poisson Dynamics}
\label{sec: SP generalization}

In many inflationary scenarios the accelerated phase can be followed by a long period of matter-dominated growth \cite{Abbott:1982af, Albrecht:1982mp, Dolgov:1982th, Kofman:1994rk, Shtanov:1994ce, Kofman:1997yn, Bassett:2000ha, Easther:2010mr, Jedamzik:2010dq, Lozanov:2016hid, Musoke:2019ima, Niemeyer:2019gab, Eggemeier:2020zeg, Eggemeier:2021smj, Eggemeier:2023nyu, Ballesteros:2024hhq}. Near the origin, the inflaton potential is assumed to have  the form $V(\phi) = m^2 \phi^2/(2 \hbar^3)$ and the dynamics of this era are then described by the Schrödinger-Poisson equation \cite{Musoke:2019ima}, 
\begin{align}
    i\hbar\dot{\psi} &= - \dfrac{\hbar^2}{2m}\nabla^2\psi + m\Phi\psi   \,,
    \label{Schrodinger}
    \\
    \nabla^2\Phi &= \hspace{1mm}4\pi Gm|\psi|^2 \,, 
    \label{Poisson}
\end{align}
where we have included dimensionful constants explicitly since Planck's constant $\hbar$ often appears in treatments of the Schr\"{o}dinger-Poisson equation.  As usual, $c$ is the speed of light and $G$ is the gravitational constant.
The wavefunction $\psi$ is related to the inflaton field $\phi$ by the ansatz \cite{Widrow:1993qq, Modirzadeh:2025gjd}
\begin{equation}
    \phi = \sqrt{\frac{\hbar^3c}{2m}}\left(\psi e^{-imc^2t/\hbar} + \psi^* e^{imc^2t/\hbar}\right)
    \label{WKB}
\end{equation}
and $\Phi \equiv \Phi(\textbf{x}, t)$ is the Newtonian gravitational potential. The local matter density is $\rho \sim m |\psi|^2$ and this system contains many individual quanta, so $\psi$ is not normalised to unity. This is  effectively ``self-gravitating quantum matter", material described by a wavefunction which responds to its own gravitational potential. 

In simple models, the mass and radius of solitons can approach the Schwarzschild limit~\cite{Eggemeier:2021smj} during the post-inflationary phase. Consequently, large amplitudes of the wavefunction $\psi$ can arise naturally in this phase, with no need for tuning. However, realistic inflationary potentials necessarily include terms beyond the quadratic minimum \cite{Planck:2018jri,BICEP:2021xfz} and we need to determine how these will influence the dynamics when $|\psi|$ becomes large.

\subsection{Inflationary Potentials}
\label{sec: inflationary potentials}

\begin{figure}[tb]
    \centering
    \includegraphics[width=0.99\linewidth]{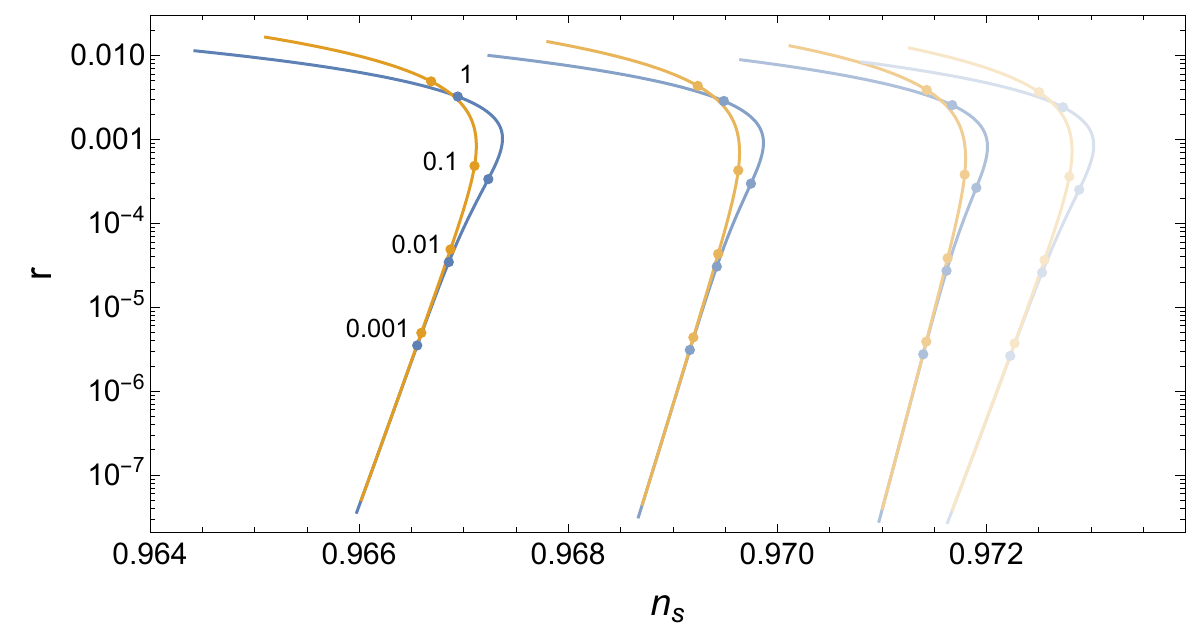}
    \caption{The spectral index ($n_s$) and tensor:scalar ratio ($r$) is plotted for KKLT inflation (orange) and its modification (blue). Labelled points show values of $F$, with $M_{Pl}=1$. Different curves correspond to different reheating temperatures $T_{\rm reh} = [10^3,10^8,10^{13}]$\,\si{GeV} and instantaneous thermalization as inflation ends. Strongest colours correspond to lowest temperatures.}
    \label{fig:spectra} 
\end{figure}

We tackle this question by analysing two scenarios; the KKLT inflation \cite{Kachru:2003aw, Kachru:2003sx, Lorenz:2007ze, Martin:2013tda}
\begin{equation}
    V(\phi) = \frac{1}{2}\frac{m^2 F^2}{\hbar^3} \left(\frac{\phi}{F}\right)^2 \frac{1}{1+(\phi/F)^2}
    \label{K}
\end{equation}
and its modification
\begin{equation}
    V(\phi) = \frac{1}{2}\frac{m^2 F^2}{\hbar^3}  \left(\frac{\phi}{F}\right)^2 \frac{1+2(\phi/F)^2}{1+(\phi/F)^2+(\phi/F)^4}\,,
    \label{QP}
\end{equation}
which we call ``quartic plateau". In both models, $F$ is a mass scale. The spectral observables \cite{Baumann:2009ds} for the two scenarios are shown in Figure~\ref{fig:spectra}. The strongest colours,  orange for the KKLT and blue for the quartic plateau, correspond to low reheating temperatures and thus long periods of early matter domination. A relatively low reheating temperature is required for soliton formation and growth, and this shifts the spectral index  $n_s$ to smaller values. Constraints are not fully consistent between  datasets; ACT+Planck+DESI give $n_s =0.9743\pm0.0034$ \cite{AtacamaCosmologyTelescope:2025blo, AtacamaCosmologyTelescope:2025nti}, while SPT+Planck+ACT \cite{SPT-3G:2025bzu} yield $n_s =0.9679\pm0.0033$. 

The amplitude of the inflationary gravitational wave background (expressed via the tensor:scalar ratio $r$) is fixed by $F$. The current bound \cite{BICEP:2021xfz} requires $F\lesssim M_{\rm Pl}$ for both scenarios. The physical motivation for KKLT inflation typically assumes that $F$ is substantially sub-Planckian~\cite{Baumann:2014nda}. There is no specific guidance for the quartic plateau model, but there are general arguments in favour of low $r$ \cite{Lyth:1996im} and thus $F$. 

Finally, the mass parameter, $m^2 = \partial^2 V/\partial\phi^2|_{\phi = 0}$ is fixed by matching to the amplitude of primordial perturbations \cite{Stewart:1993bc, Baumann:2009ds, Adshead:2010mc},
\begin{equation}
    A_s = \dfrac{1}{12\pi^2M_{Pl}^6}\dfrac{V^3}{V'^2}\,,
\end{equation}
Taking  $A_s = 2.1\times10^{-9}$ \cite{Planck:2018vyg} and $F = 10^{-3}M_{Pl}$, KKLT inflation needs $m = 5.45 \times 10^{-4} M_{Pl}$, while modified quartic plateau potential has $m \sim 3.27\times10^{-4}\,M_{Pl}$. One criterion for the non-relativistic treatment of the Klein-Gordon equation on sub-horizon scales is that $H\ll m$ \cite{Easther:2010mr, Musoke:2019ima, Eggemeier:2021smj}. For quadratic inflation, $H\sim m$ at the end of inflation and, since $H$ decreases with time, this condition is met after a few e-folds of matter-dominated growth. However, since $\phi_{\mathrm{end}} \sim F$ in our models, the condition $H \ll m$ is satisfied when inflation ends when $F$ is small.

\subsection{Evolution Equations}
\label{sec: guiding equations}

We incorporate self-interactions into the Schr\"{o}dinger-Poisson equation using the Taylor expansion of our potentials at lowest order, 
\begin{equation}
    V(\phi) = \frac{m^2F^2}{2\hbar^3}\left[\left(\frac{\phi}{F}\right)^2\pm\left(\frac{\phi}{F}\right)^4\right]\,,
    \label{4th order potentials}
\end{equation}
where the minus refers to the KKLT potential \eqref{K} (attractive couplings) and the plus to the quartic plateau model \eqref{QP} (repulsive couplings) and $m$ is the inflaton mass, which is fixed by the measured amplitude of the primordial perturbations, as discussed above. Crucially, self-interactions have the same magnitude, but opposite signs.

Given our focus on solitons in halo interiors we can neglect the expansion of the universe. Moreover, we can drop fast-oscillating terms in our non-relativistic limit \cite{Namjoo:2017nia, Salehian:2020bon, Kirkpatrick:2020fwd}, which gives rise to the Gross-Pitaevskii-Poisson equation \cite{Dalfovo:1999zz, Boehmer:2007um}
\begin{eqnarray}
    i\hbar\dot{\psi} &=& - \dfrac{\hbar^2}{2m}\nabla^2\psi + m\Phi\psi \pm mc^2\,\frac{3}{2}V_m\psi|\psi|^2 \label{eq:ihbarphidot} \\
    \nabla^2\Phi &=& \hspace{1mm}4\pi Gm|\psi|^2\left[1 \pm \frac{3}{4}V_m|\psi|^2\right]
  \,,
    \label{EoM - Poisson}
\end{eqnarray}
where $V_m \equiv \hbar^3c/(mF^2)$ is a volume scale.

\subsection{Dimensionless units}
\label{sec: dimensionless units}
 
It is convenient to write Schrödinger-Poisson systems and their extensions in terms of the dimensionless quantities
\begin{equation}
        t' = \frac{mc^2}{\hbar}\,t\,, \quad 
        \textbf{x}' = \frac{mc}{\hbar}\,\textbf{x}\,,  \quad 
        \Phi' = \frac{\Phi}{c^2} \, , \quad 
        \psi' = \frac{\hbar}{c^2}\sqrt{\frac{G}{m}}\,\psi\,.
        \label{change of var}
\end{equation}  
The resulting dimensionless system \eqref{eq:ihbarphidot} - \eqref{EoM - Poisson} then reads
\begin{align}      
    i\frac{\partial\psi'}{\partial t'} &= - \dfrac{1}{2}\nabla'^2\psi'+ \Phi'\psi' \pm \frac{3}{2}V_m'\psi'|\psi'|^2\\
    \nabla'^2\Phi' &= 4\pi|\psi'|^2\left[1 \pm \frac{3}{4}V_m'|\psi'|^2\right]   \,,
\end{align}
where the dimensionless volume parameter is 
\begin{equation}
    V_m' = \frac{c^4m}{\hbar^2G}\,V_m = \frac{\hbar c^5}{GF^2}\,.
    \label{dimensionless volume}
\end{equation}
In natural units ($\hbar = c = 1$), it reduces to $V_m' = 1/(GF^2)$, where $G =  M_{Pl}^{-2}$ is Newton's gravitational constant and $M_{Pl} \sim 2.43 \times 10^{18}\,$\si{\giga eV} is the reduced Planck mass. 

In what follows, the system above is written as 
\begin{align}      
    i\dot{\psi} &= - \dfrac{1}{2}\nabla^2\psi+ \Phi\psi \pm \frac{3}{2}V_m\psi|\psi|^{2} \label{dimensionless EoM}\\
    \nabla^2\Phi &= 4\pi|\psi|^2\left[1 \pm \frac{3}{4}V_m|\psi|^{2}\right]\,,    
    \label{dimensionless Poisson}
\end{align}
where the primes are now omitted. The presence of $\hbar,c$ or $m$ should clarify whether we are referring to the dimensionful or dimensionless equations.

\subsection{Pressure}
\label{sec: pressure}

Localised solutions of the full Einstein-Klein-Gordon system for a complex scalar field are known as boson stars \cite{Kaup:1968zz, Ruffini:1969qy, Mielke:1980sa, Colpi:1986ye, Schunck:2003kk, Liebling:2012fv} and pressure support from the $T_{ij} = p_{\phi} g_{ij}$ terms can play a key role in their dynamics. However, these do not appear in the Schr\"{o}dinger-Poisson equation so we need to check that they are negligible.

We start with\footnote{The full derivation in Appendix \ref{sec: full derivation}.}
\begin{equation}
   T_{00} = \rho_{\psi} c^2 = m c^2|\psi|^2\left[1 \pm \frac{3}{4}V_m|\psi|^2\right]
   \label{en dens}
\end{equation}
and the spatial components
\begin{equation}
    T_{ij} = \mp\,\delta_{ij}mc^2\,\frac{3}{4}V_m|\psi|^4\,.
\end{equation}
The corresponding isotropic pressure for our models is therefore
\begin{equation}
    p_{\psi} = \frac{1}{3}\,g^{ij}T_{ij} = \mp mc^2\,\frac{3}{4}V_m|\psi|^4 \,,
    \label{pressure}
\end{equation}
where, this time, the minus sign refers to the quartic plateau potential and the plus sign to the KKLT. The subscript ``$\psi$" denotes quantities expressed in terms of the complex field in the WKB limit. The quadratic term $m|\psi|^2$ in \eqref{en dens} is the rest-mass contribution to the energy density which is corrected by the self-interactions. 

The pressure is exactly proportional to this correction: when this ceases to be small, the non-relativistic approximation \eqref{dimensionless EoM} - \eqref{dimensionless Poisson} no longer holds. In order to compare the pressure with the energy density, we use the rescaled quantities defined in \eqref{change of var} to write
\begin{align}
    \rho'_{\psi} =& \,|\psi'|^2\left[1\pm\frac{3}{4}V_m'|\psi'|^2\right]\hspace{3mm}\text{and}\\
    p'_{\psi} =&\, \mp\frac{3}{4}V_m'|\psi'|^4\,,
    \label{dimensioless en - press}   
\end{align}
where we have defined the dimensionless counterparts of the energy density and pressure as
\begin{equation}
    \rho_{\psi}' = \frac{\hbar^2G}{m^2c^4}\rho_{\psi}\hspace{3mm}\text{and}\hspace{3mm}
    p_{\psi}' = \frac{\hbar^2G}{m^2c^6}p_{\psi}
\end{equation}
The essential requirement for Newtonian treatment to hold is $|\rho'_{\psi}| \gg |p'_{\psi}|$. 

\begin{figure}
    \centering
    \includegraphics[width=0.99\linewidth]{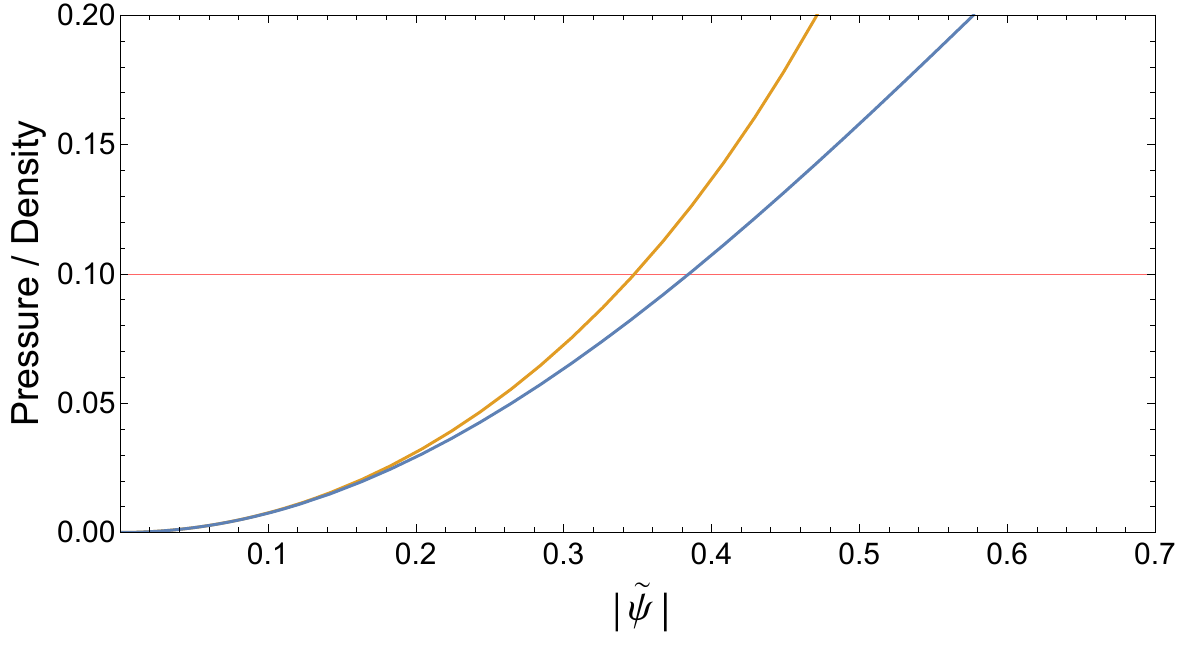}
    \caption{Ratio between pressure and energy density for the KKLT model (orange) and its quartic plateau modification (blue) as a function of the rescaled central value $\tilde{|\psi|} = |\psi'|/|\psi'|_{\rm end}$. Relativistic corrections are needed for $\tilde{|\psi|}\gtrsim 0.35$.}
    \label{fig: pressure over density} 
\end{figure}

The maximal value of $\rho'$ is at the soliton centre and we can usefully quantify its amplitude in terms of $\phi_{\rm end}$, the value of $\phi$ at the end of inflation. When $F \lesssim M_{\rm Pl}$ is $\phi_{\rm end} \approx F$.  Via the WKB ansatz\footnote{Starting from the WKB splitting, $\phi^2 = \hbar^3c|\psi|^2/m$. Using the dimensionless wavefunction via \eqref{change of var}, $\phi^2 = \hbar c^5|\psi'|^2/G$. Recalling that $V_m' = \hbar c^5/(GF^2)$, we get $\phi^2 = V_m'F^2|\psi'|^2$. Once the harmonic ansatz is imposed, the maximal value of the wavefunction corresponds to the soliton height, $|\psi'|=f_0$.}, we can express the central value of the wavefunction, $|\psi'|$, in terms of the central field value as $(\phi/F)^2 = V_m'|\psi'|^2$. At the end of inflation, this gives $\phi_{\rm end}/F = \sqrt{V_m'}\,|\psi'|_{\rm end}=1$, which defines the reference value $|\psi'|_{\rm end}=1/\sqrt{V_m'}$. To facilitate comparison between different choices of $F$, the wavefunction will be rescaled as $\tilde{|\psi|} = |\psi'|/|\psi'|_{\rm end}$.  Figure \ref{fig: pressure over density} displays the ratio $|p'_\psi|/|\rho'_\psi|$ for both models. If we set a $10\%$ threshold, this gives $\tilde{|\psi|}\lesssim0.4$, for the quartic plateau potential and $\tilde{|\psi|} \lesssim 0.35$ for the KKLT model. This is independent of $F$ in the sub-Planckian limit.

\section{Numerical Methods}
\label{sec: numerical methods}

Solitons grow during a matter-dominated stage following inflation \cite{Musoke:2019ima, Niemeyer:2019gab, Eggemeier:2020zeg, Eggemeier:2021smj}. Soliton profiles in the Gross-Pitaevskii-Poisson system have been studied in other contexts, but we compute them from scratch here for clarity. Treatments of  interactions often vary the strength of these while holding the central amplitude fixed, but from our perspective the opposite approach is more physically relevant. 
In the following, we focus exclusively on dimensionless quantities given in equations \eqref{change of var} and \eqref{dimensionless volume}, omitting the primes. We look for spherically symmetric solutions of the form \cite{Paredes:2015wga} 
\begin{align}
    &\psi(t, \textbf{x}) = e^{i\beta t}f(r)\,,\\
    \label{soliton}
    &\Phi(t, \textbf{x}) = \varphi(r)\,,
\end{align}    
where $\beta$ is a dimensionless propagation constant and the energy eigenvalue of $\psi(t,\textbf{x})$, while $r = |\textbf{x}|$. 

In the Newtonian regime soliton heights must be somewhat smaller than $F$ to keep $p/\rho$ from becoming large. Corrections to the Poisson equation are then guaranteed to be negligible, since they are equal to  $p/\rho$. As a result, we can restrict our attention to
\begin{align}
    &-\dfrac{1}{2}f''(r) - \dfrac{1}{r}f'(r)+ \tilde{\varphi}(r) f(r) +\lambda f(r)^3 = 0 \label{eq: eom}\\
    &\tilde\varphi''(r) + \dfrac{2}{r}\tilde\varphi'(r) - 4\pi f^2(r) =0
    \,,
    \label{soliton profile system}
\end{align}
where we have defined $\tilde{\varphi}(r) = \varphi(r) + \beta$ and the $' \equiv \partial/\partial r$. For our two models,
\begin{eqnarray}
    \lambda_{KKLT}  &=& -\frac{3}{2}V_m \quad \text{and}\\
    \lambda_{QP} &=& \frac{3}{2} V_m\,.
\end{eqnarray}
For the quartic plateau model, the positive self-coupling works against gravity in the equation of motion whereas in the KKLT both terms contribute in the same direction.

In the pure Schr{\"o}dinger-Poisson case, only one soliton profile needs to be computed~\cite{Paredes:2015wga}, whereas the self-coupled case has a one-parameter family of profiles. Setting $r = \sqrt{\sigma}\bar{r}$, $g(\bar{r}) = \sigma f(\sqrt{\sigma}\bar{r})$ and rescaling and shifting the gravitational potential $\bar{\varphi}(\bar{r}) = \sigma\tilde{\varphi}(\sqrt{\sigma}\bar{r})$, we get

\begin{align} \label{eq:gpp1}
    & - \dfrac{1}{2}g''(\bar{r}) - \dfrac{1}{\bar{r}}g'(\bar{r})+ \bar{\varphi}(\bar{r}) g(\bar{r}) + \tilde{\lambda} g^3(\bar{r}) = 0 \\
    & \bar{\varphi}''(\bar{r}) + \dfrac{2}{\bar{r}}\bar{\varphi}'(\bar{r}) - 4\pi g^2(\bar{r}) = 0\,,
    \label{soliton system truncated}
\end{align}
where $\tilde{\lambda} = \lambda/\sigma$ is the effective self-interaction coefficient. These solutions are parametrised by $\sigma$; we can either vary $f_0$ in \eqref{eq: eom} - \eqref{soliton profile system} or set $g_0 =1$ and vary~$\sigma$. Each choice of $\sigma$ corresponds to a unique value of $f_0$ via $\sigma \equiv 1/f_0$. This guarantees that a solution in terms of $g(\bar r)$ describes the same physical profile in terms of $f(r)$.

\begin{figure}
    \centering
    \includegraphics[width=0.99\linewidth]{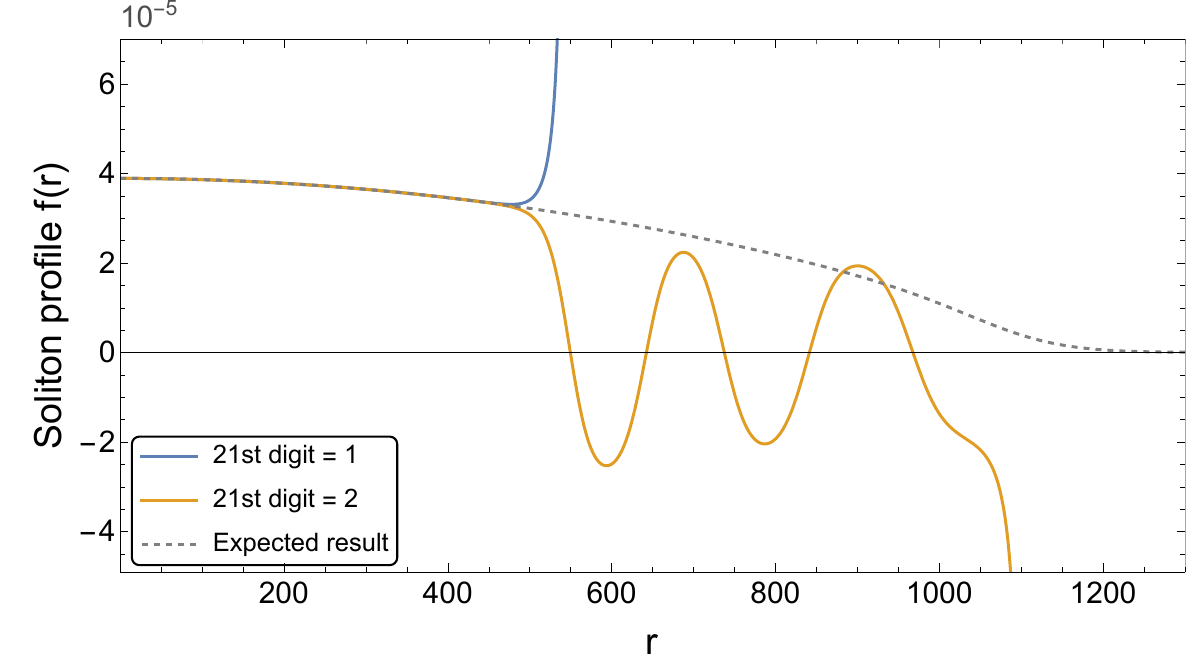}
    \caption{Two initial guesses for $\tilde{\varphi}_0$ are shown for $f_0 = 3.9 \times 10^{-5}$ with the quartic plateau potential and $F=0.001\,M_{Pl}$. They bracket but do not deliver the full answer, despite only differing after their 20th digit. The coordinate $r=|\textbf{x}|$ is the dimensionless radius as defined in \eqref{change of var}, omitting the prime. Note that the central value ($\tilde f_0 \sim 0.04$) is one order of magnitude smaller than the value that saturates the Newtonian limit.}
    \label{shooting fail}
\end{figure}

The shooting method sets $f'(0) = 0$ and $\tilde{\varphi}'(0) = 0$ to ensure smoothness at the origin and then adjusts   $\tilde\varphi(0)\equiv\tilde\varphi_0$ to find a solution for $f(r)$ that is monotonic and approaches  zero from above as $r\to\infty$. 
This works well for any value of $f_0$ with the KKLT model but $\tilde \varphi_0$ must be specified with extreme precision when $f_0$ is at upper end of its allowed range following quartic plateau inflation, as a consequence of positive (repulsive) self-interaction.  Figure~\ref{shooting fail} shows two trial solutions for which $\tilde{\varphi}_0$ differs by $\mathcal{O}(10^{-20})$.  

Cases where shooting fails are solved with a relaxation method. We rewrite the Gross-\-Pitaevskii–Poisson equation as
\begin{align}
    & - \dfrac{1}{2}\left[l''(\bar{r})+ l'(\bar{r})^2\right] - \dfrac{1}{\bar{r}}l'(\bar{r})+ \left[\phi(\bar{r})-E_1\right] + \tilde{\lambda} e^{2l(\bar{r})} = 0\\
    & \phi''(\bar{r}) + \dfrac{2}{\bar{r}}\phi'(\bar{r}) - 4\pi  e^{2l(\bar{r})} = 0\,,
    \label{soliton system logarithm}
\end{align}
where $l(\bar{r}) = \ln [g(\bar{r})]$ and $\phi(\bar{r})-E_1 = \sigma\left[\varphi(\sqrt{\sigma}\bar{r})+\beta\right] = \bar{\varphi}(\bar{r})$,

finite differencing the derivatives. We then  choose $l(\bar r)$ at fixed values of $\bar r$ that minimise the residuals of these points with respect to a suitable loss-function. The logarithmic expression for the profile ensures that the relative error between points in the tail does not become excessively noisy. We verified convergence by changing the number of points, maximum radius and the form of the loss function.\footnote{We will discuss the methods in a separate, forthcoming paper.}

Finally, the dimensionless soliton mass is the integral of the dimensionless mass density $|\psi|^2 = f^2(r)$ over the volume
\begin{equation}
     M_{\rm sol} = 4\pi\int_0^{r_{\rm max}} r^2f^2(r) dr\,.
     \label{mass}
\end{equation}
The half-mass radius $r_{1/2}$ is extracted from the half-width at half-maximum (HWHM) of $f^2(r)$ and we approximate the dimensionless radius of the soliton by $r_{\rm sol} \sim 2r_{1/2}$.

\section{Post Inflationary Solitons}
\label{sec: results}

We now analyse the solitons supported by our inflationary scenarios. The relation $\phi_{\rm end} \approx F$ gives a natural scale against which to measure $|\psi|$; we write $\tilde f =f/(F/M_{\rm Pl})$ and note that the Newtonian limit requires $\tilde f \lesssim 0.35$ for both models. In the following we set $\hbar = c = 1$ and $G = M_{Pl}^{-2}$ and focus on $F\ll M_{Pl}$ or $V_m=1/(G F^2)\gg1$. 
The self-interaction term in \eqref{eq: eom} increases as $F$ decreases, since $V_m$ depends inversely on $F$. In this case the contrast is with $\tilde\varphi( r)f( r)$, so that, in the small-$F$ limit, it can significantly modify the soliton profile while remaining non-relativistic.

\begin{figure}
    \centering
    \includegraphics[width=0.99\linewidth]{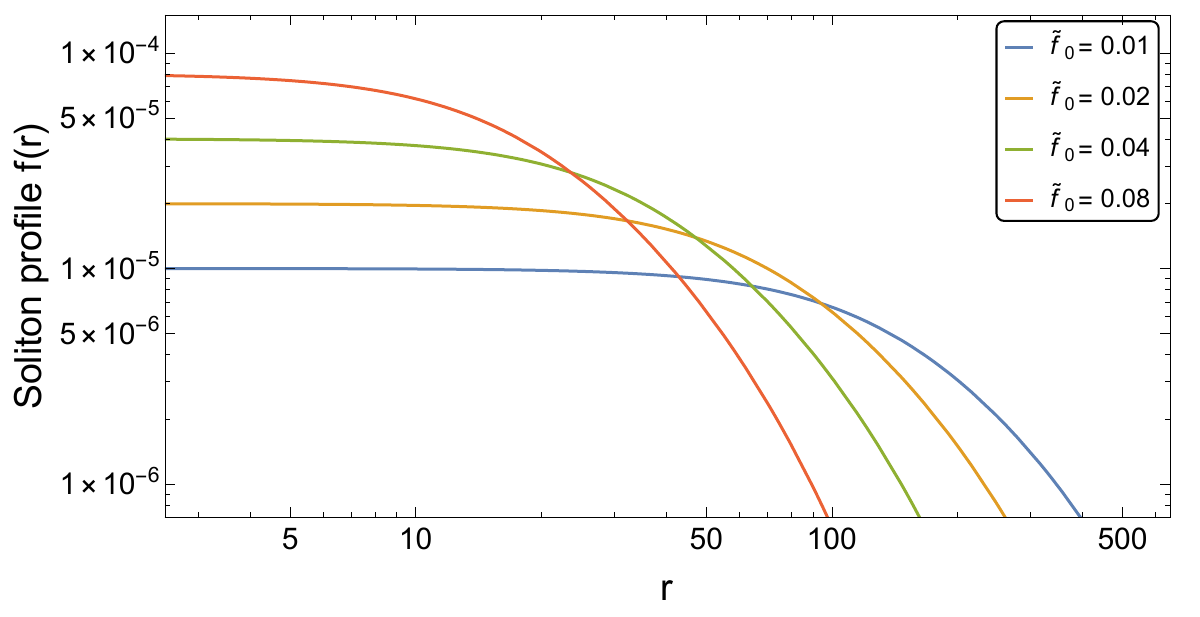}
    \includegraphics[width=0.99\linewidth]{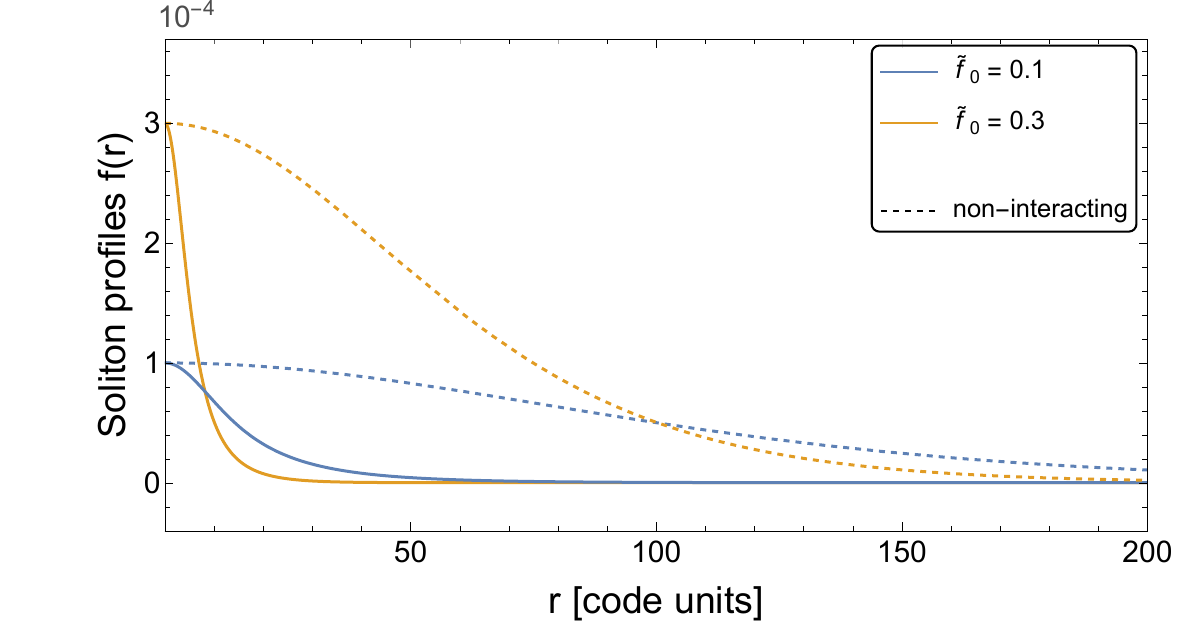}
    \caption{Soliton profiles found via shooting method for increasing values of $\tilde{f}_0$ from KKLT inflationary model ($F=0.001\,M_{Pl}$). The radial coordinate matches \eqref{change of var}.}
    \label{KKLT profiles}
\end{figure}

\begin{figure}
    \centering
    \includegraphics[width=0.99\linewidth]{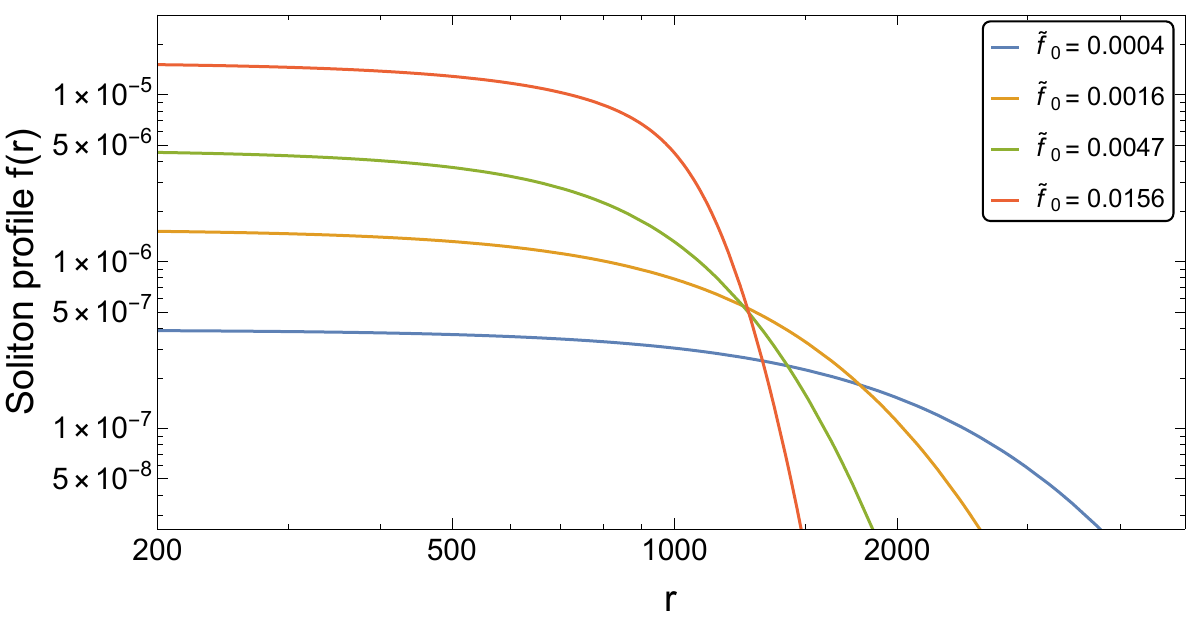}
    \includegraphics[width=0.99\linewidth]{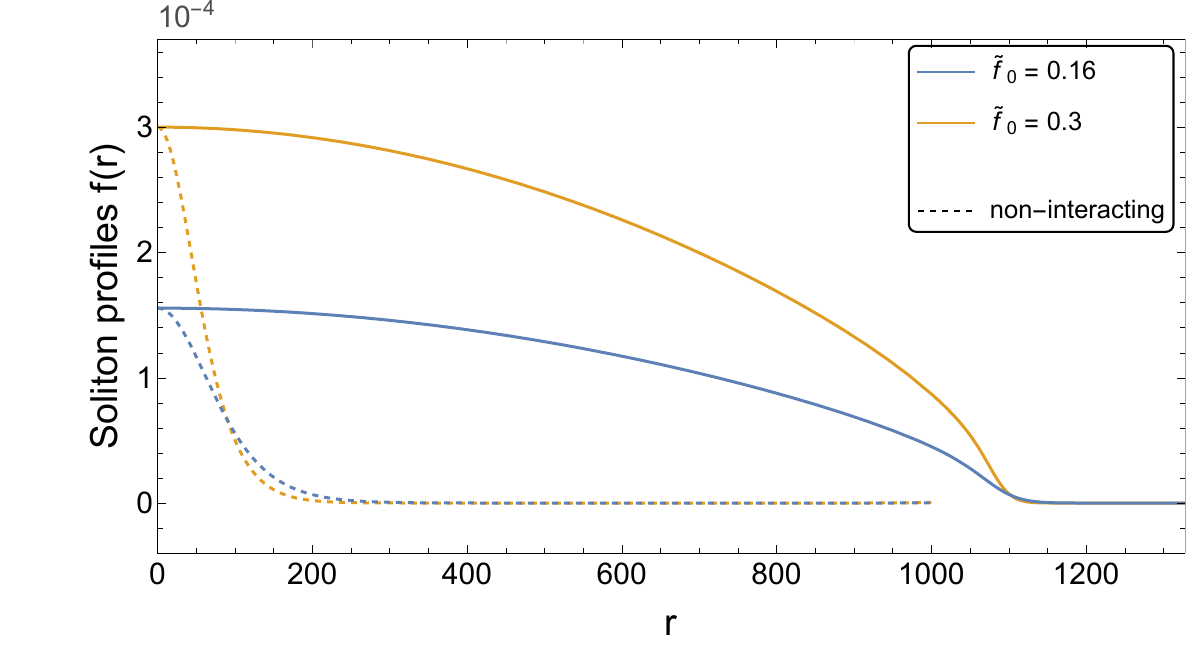}
    \caption{Quartic plateau soliton profiles ($F=0.001\,M_{Pl}$). For small $\tilde f_0$ the profile get narrower and taller as  $\tilde f_0$ increases, matching the non-interacting case. For larger values the width is essentially fixed.}
    \label{QP profiles}
\end{figure}

The KKLT profiles are shown in Figure \ref{KKLT profiles} and the quartic plateau ones in Figure~\ref{QP profiles}.
 KKLT leads to self-interactions that contribute with the same sign as gravity; these solitons become increasingly narrower than their non-interacting counterparts as $\tilde{f}_0$ increases. On the other hand, repulsive self-interactions arising from the quartic plateau potential lead to ``puffy'' solitons at large $\tilde f_0$. Initially, the HWHM shrinks as $\tilde{f}_0$ grows, but reverses direction as $\tilde{f}_0$ approaches the limit of the non-relativistic regime.

\begin{figure}
    \centering
    \includegraphics[width=0.99\linewidth]{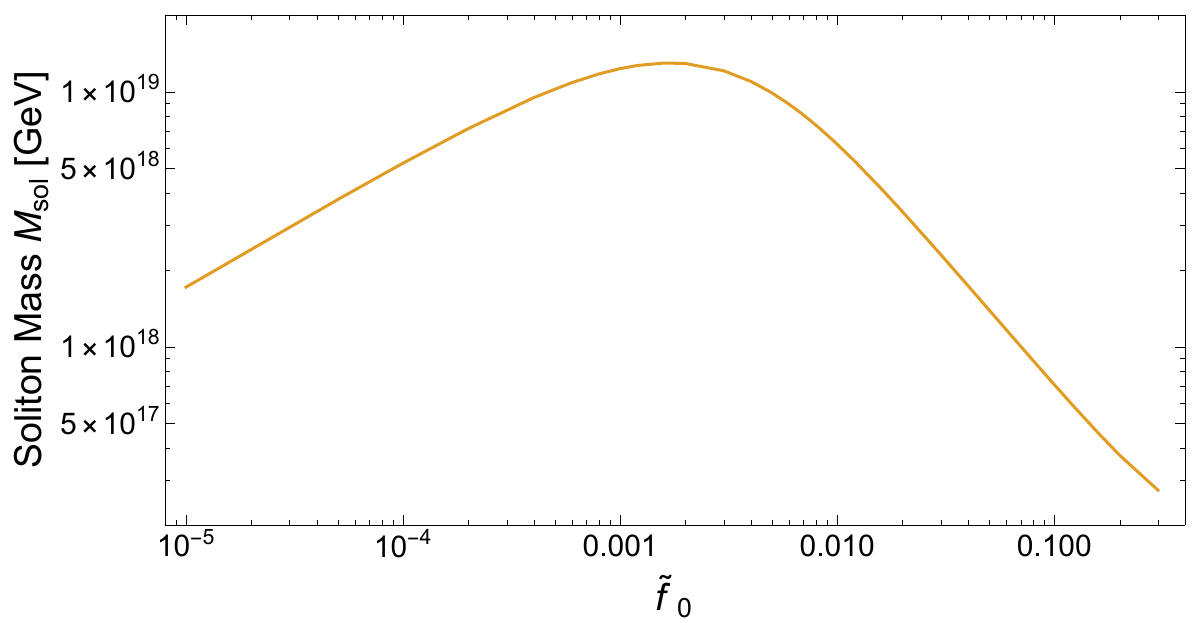}
    \includegraphics[width=0.99\linewidth]{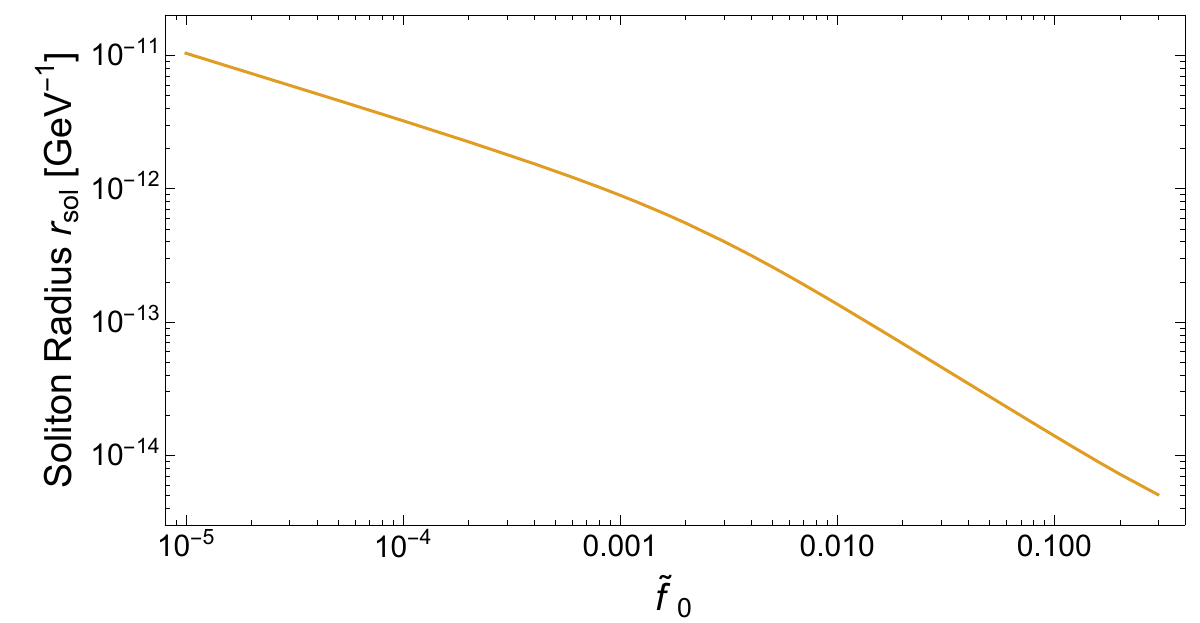}
    \caption{KKLT soliton masses (top) and radii (bottom) as a function of $\tilde{f}_0$.}
    \label{KKLT masses and radii}
\end{figure}

\begin{figure}
    \centering
    \includegraphics[width=0.99\linewidth]{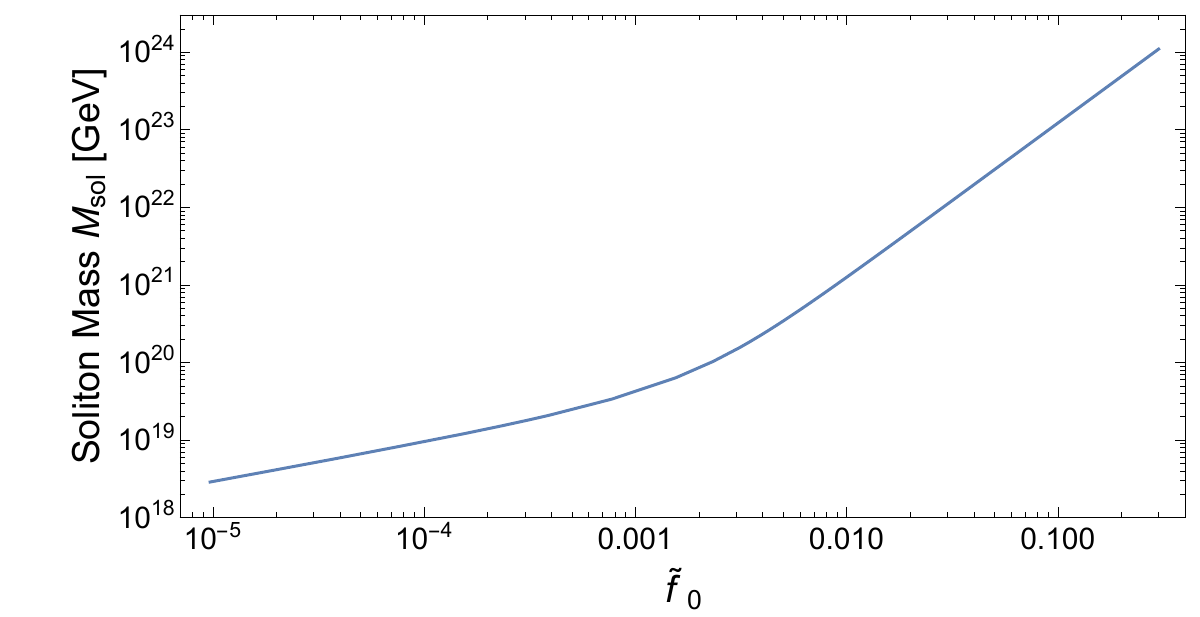}
    \includegraphics[width=0.99\linewidth]{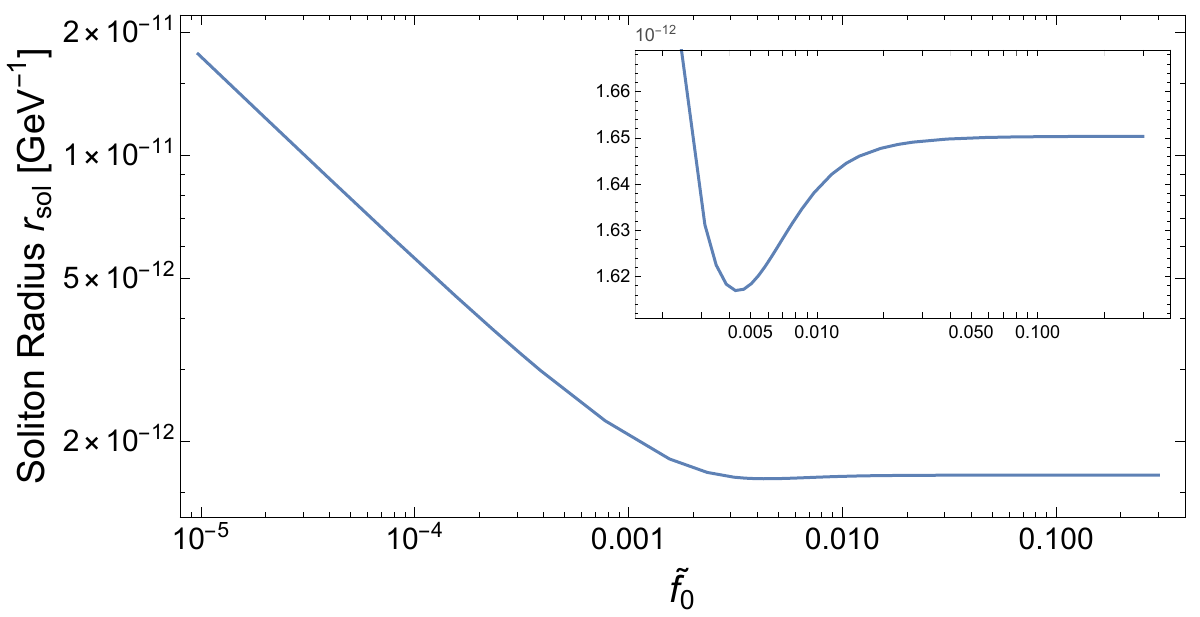}
    \caption{Quartic plateau model soliton masses (top) and radii (bottom) as a function of $\tilde{f}_0$.}
    \label{QP masses and radii}
\end{figure}

\begin{figure}
    \centering
    \includegraphics[width=0.99\linewidth]{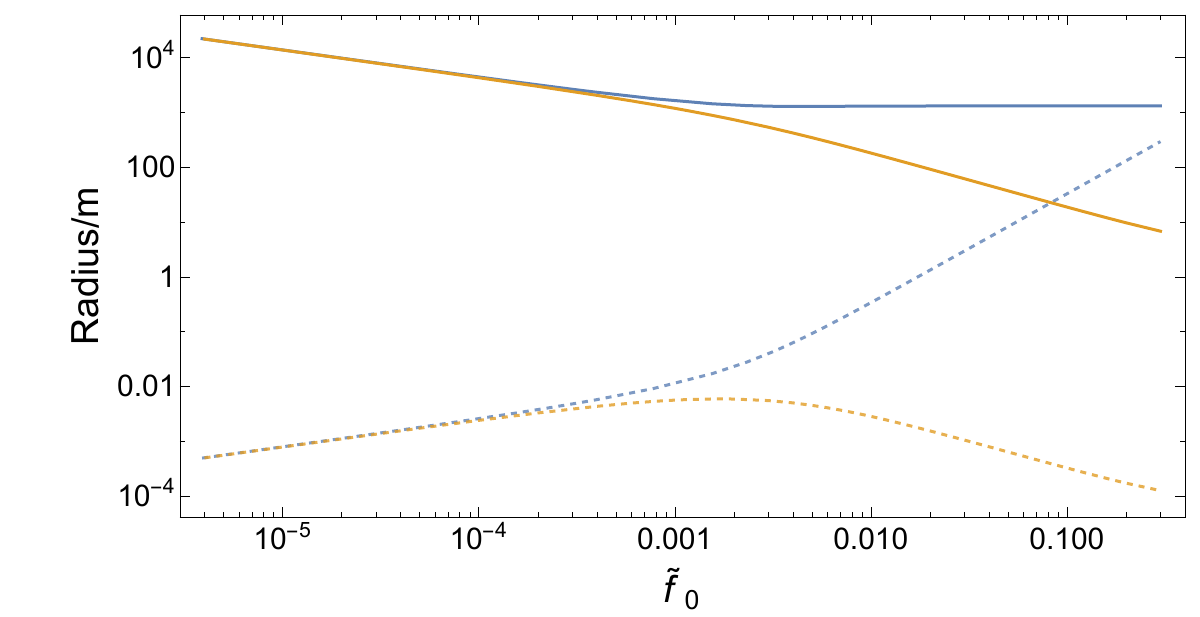}
    \caption{Schwarzschild radius (dashed lines) as a function of $\tilde{f}_0$ compared to the soliton radius (solid lines) for the KKLT (orange) and quartic plateau (blue) models. To demonstrate that the profiles overlap exactly at small $\tilde f_0$, we normalize the radius by the inflaton mass, which is slightly different for the two models.}
    \label{QP Schwar}
\end{figure}

Figures \ref{KKLT masses and radii} and \ref{QP masses and radii} show the masses and HWHM radii for the two models as a function of $\tilde f_0$. The KKLT radii decrease monotonically, with a stepper decrease at larger $\tilde f_0$ as the nonlinear terms become important. As a result, the mass reaches a maximum and then drops, in contrast to the non-interacting limit. This is consistent with the notion of a critical mass in the attractive, self-interacting case  \cite{Chavanis:2011zi, Chavanis:2011zm, Chavanis:2016dab, Levkov:2016rkk, Chen:2020cef}. The outcome is that KKLT soliton would be much less massive than their quartic plateau counterparts as their central amplitudes increase. Conversely, the radius in the quartic plateau potential approaches a fixed value, with a small dip at moderate $\tilde f_0$. For high central values in the repulsive case, the Schwarzschild radius approaches the soliton radius (Figure \ref{QP Schwar}). At $\tilde{f}_0 = 0.3$, $R_{S} \sim 0.2\, r_{\rm sol}$, clearly highlighting the breakdown of the Newtonian regime.

\begin{figure}
    \centering
    \includegraphics[width=\linewidth]{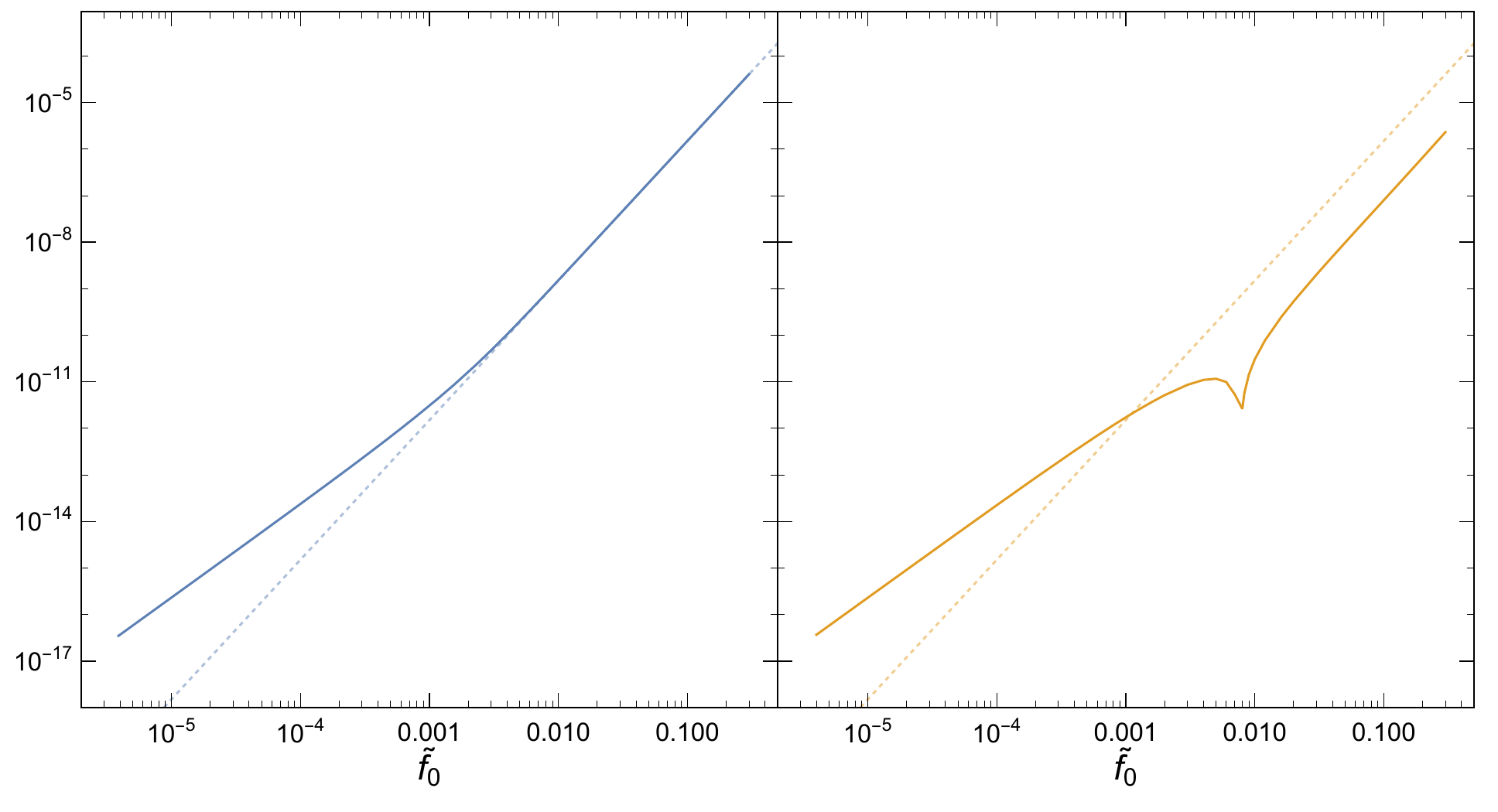}
    \caption{Comparison between the central strength of self-interactions $\pm 3 V_m f_0^3/2$ and the mass term $\tilde\varphi_0f_0$ in the EoM \eqref{eq: eom} as a function of increasing $\tilde{f}_0$ ($F=0.001 \,M_{Pl}$). In blue, the inflationary potential is described by the quartic plateau model. The KKLT model is presented in orange. We take the absolute values of the two terms to compare their magnitude.}
    \label{mass vs self}
\end{figure}

To understand the qualitative evolution of the soliton shape, we examine the competition between the mass term $\tilde{\varphi}(r)f(r)$ and the self-interactions \eqref{eq: eom}. Figure \ref{mass vs self} compares the two contributions at the origin for the two models. For the quartic plateau potential, the two contributions become almost identical as $\tilde f_0$ increases, suggesting that the Thomas-Fermi regime has been reached and that the quantum pressure in the equation of motion can be neglected \cite{Boehmer:2007um, Chavanis:2011zm, Chavanis:2011zi}. For the KKLT model, both contributions are negative, promoting collapse. The self-interaction term is subdominant at small $\tilde{f}_0$ but eventually overtakes the mass term as the central density grows. 

Physically, solitons  in the early universe will not be fully time-independent (beyond  adiabatic growth), since they will be excited by their environment. As a proxy for a full stability analysis \cite{Colpi:1986ye, Schiappacasse:2017ham, Croon:2018ybs, Li:2020ryg, Guo:2020tla, Zagorac:2021qxq}, we examined the impact of small radial perturbations on the solitons, mapping $r\rightarrow 1.01 r$. This is easy numerically, since it does not break the radial symmetry.\footnote{We used \textsf{PyUltraRound}, a derivative version of \textsf{PyUltraLight}  \cite{Edwards:2018ccc}.}

\begin{figure}
    \centering
    \includegraphics[width=0.5\linewidth]{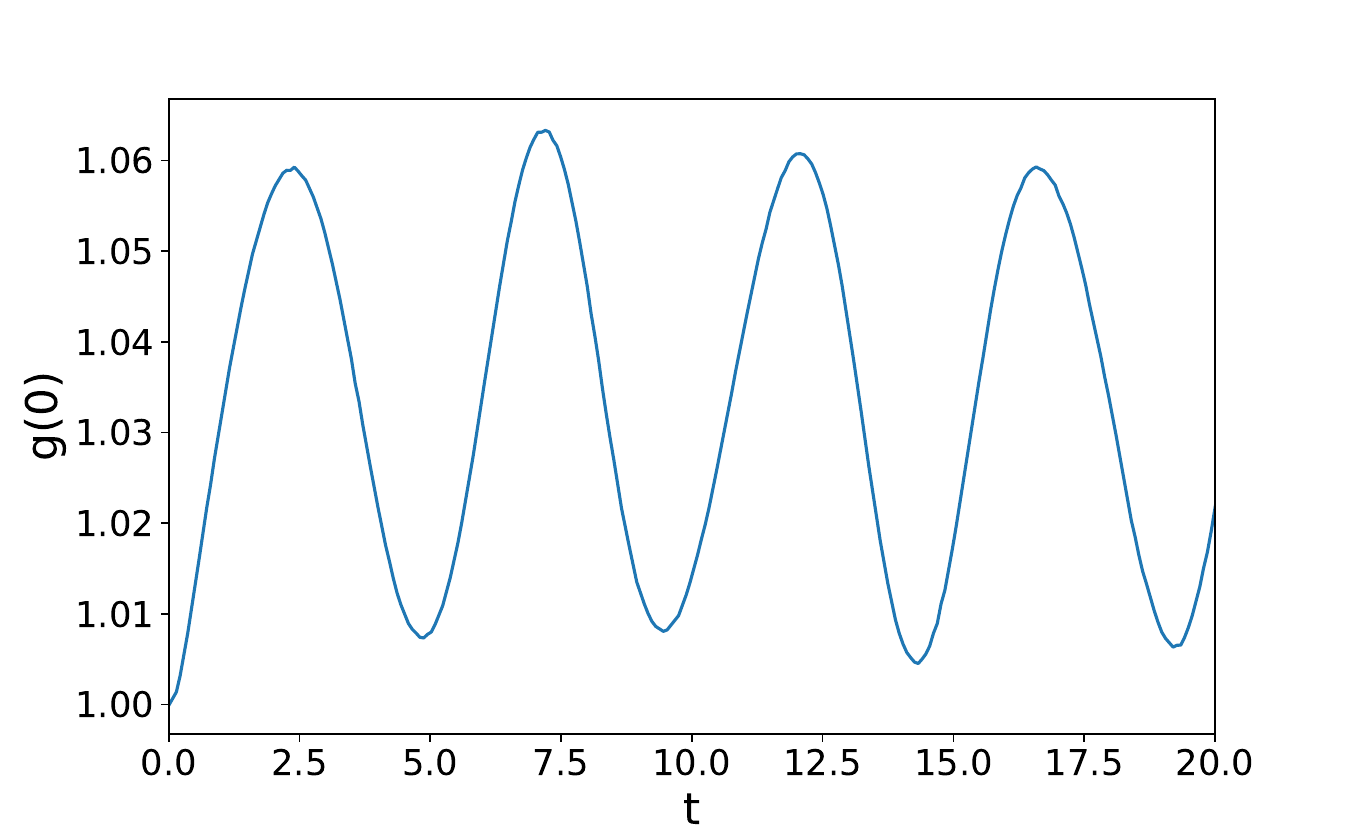}\includegraphics[width=0.5\linewidth]{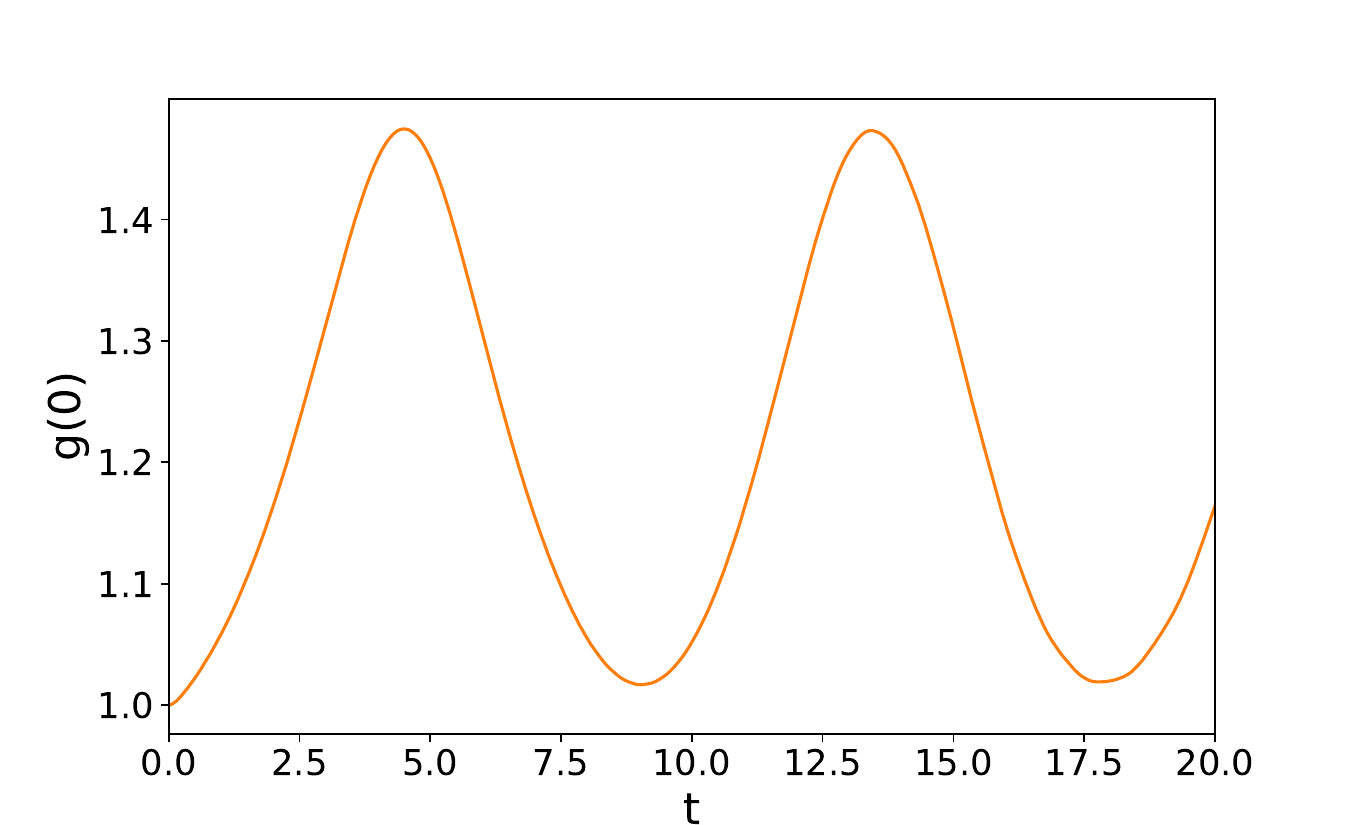}
    \includegraphics[width=0.5\linewidth]{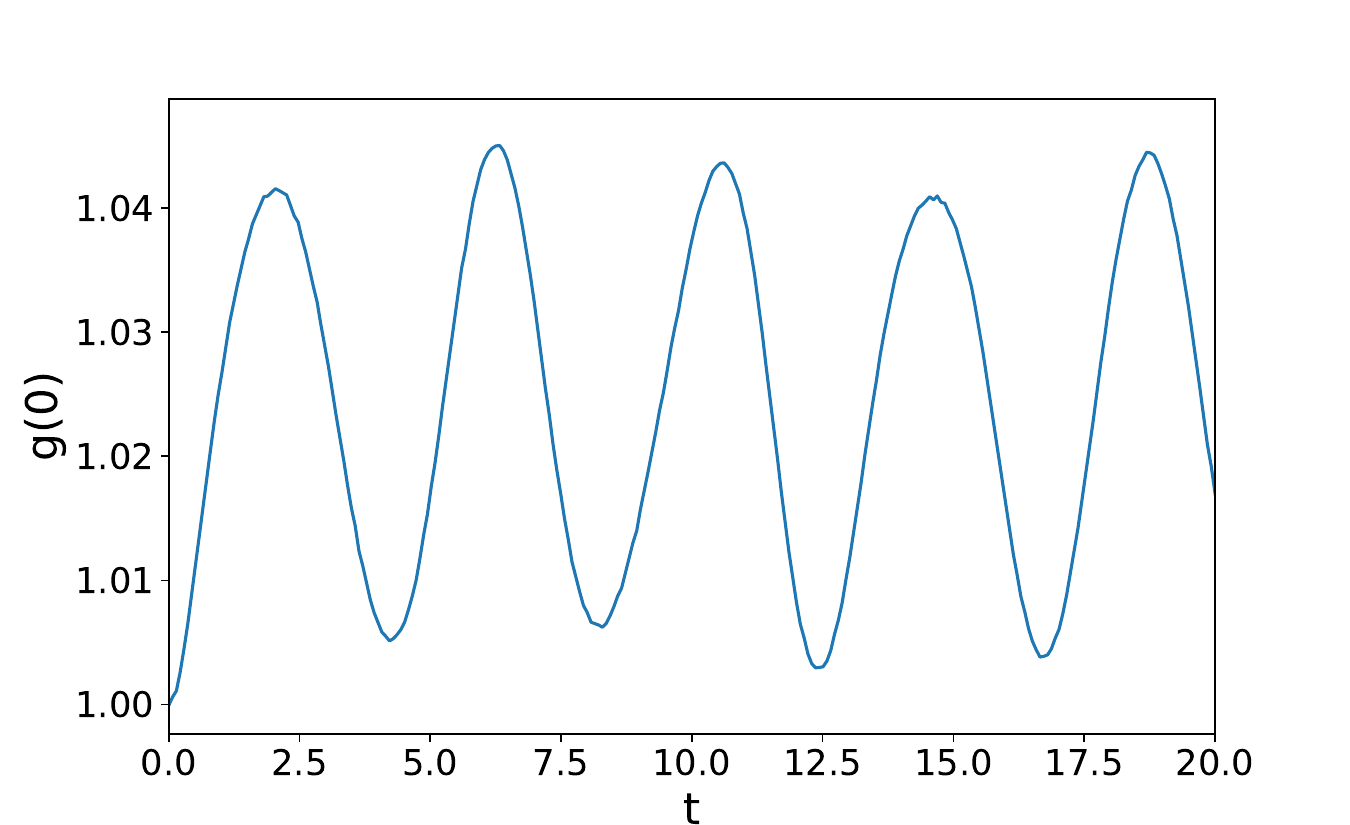}\includegraphics[width=0.5\linewidth]{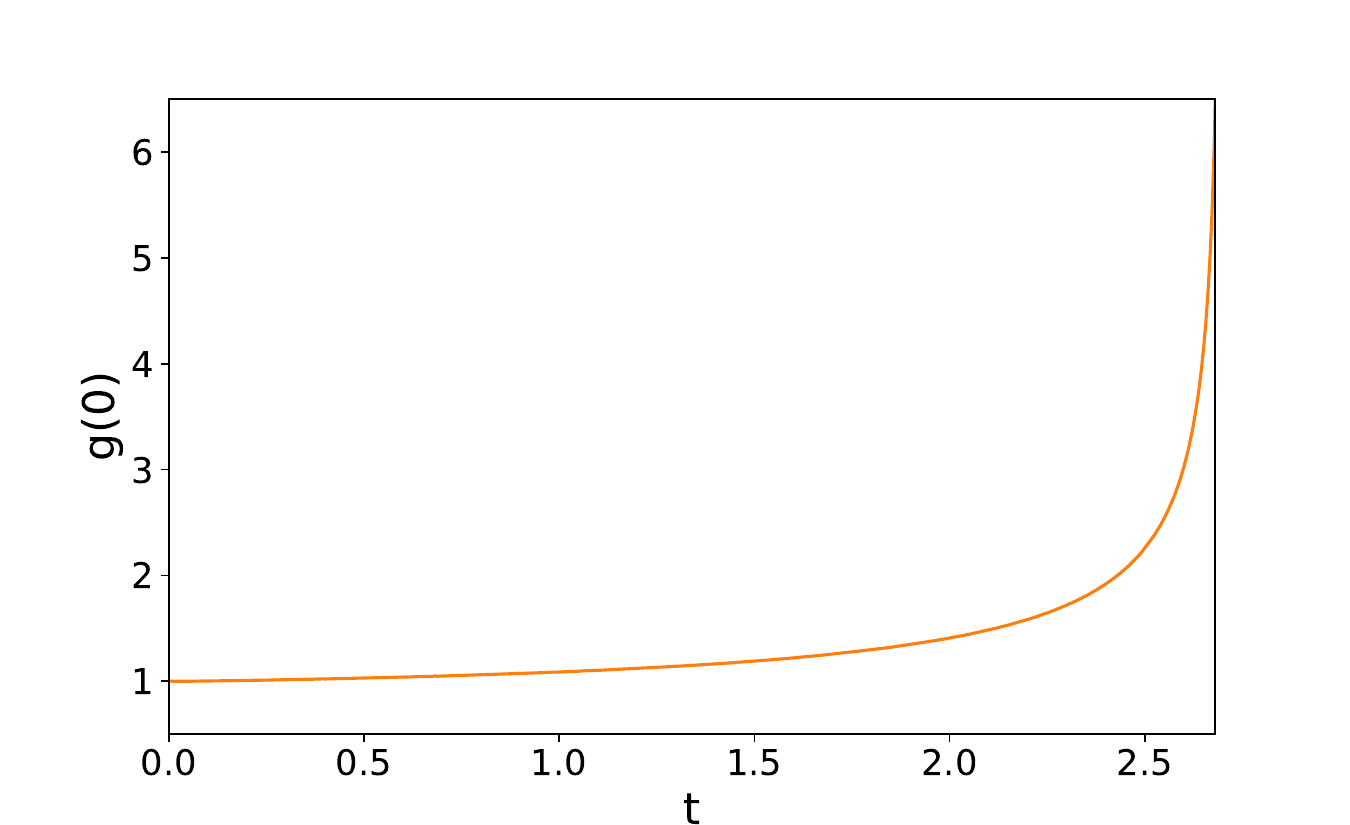}

    \includegraphics[width=0.5\linewidth]{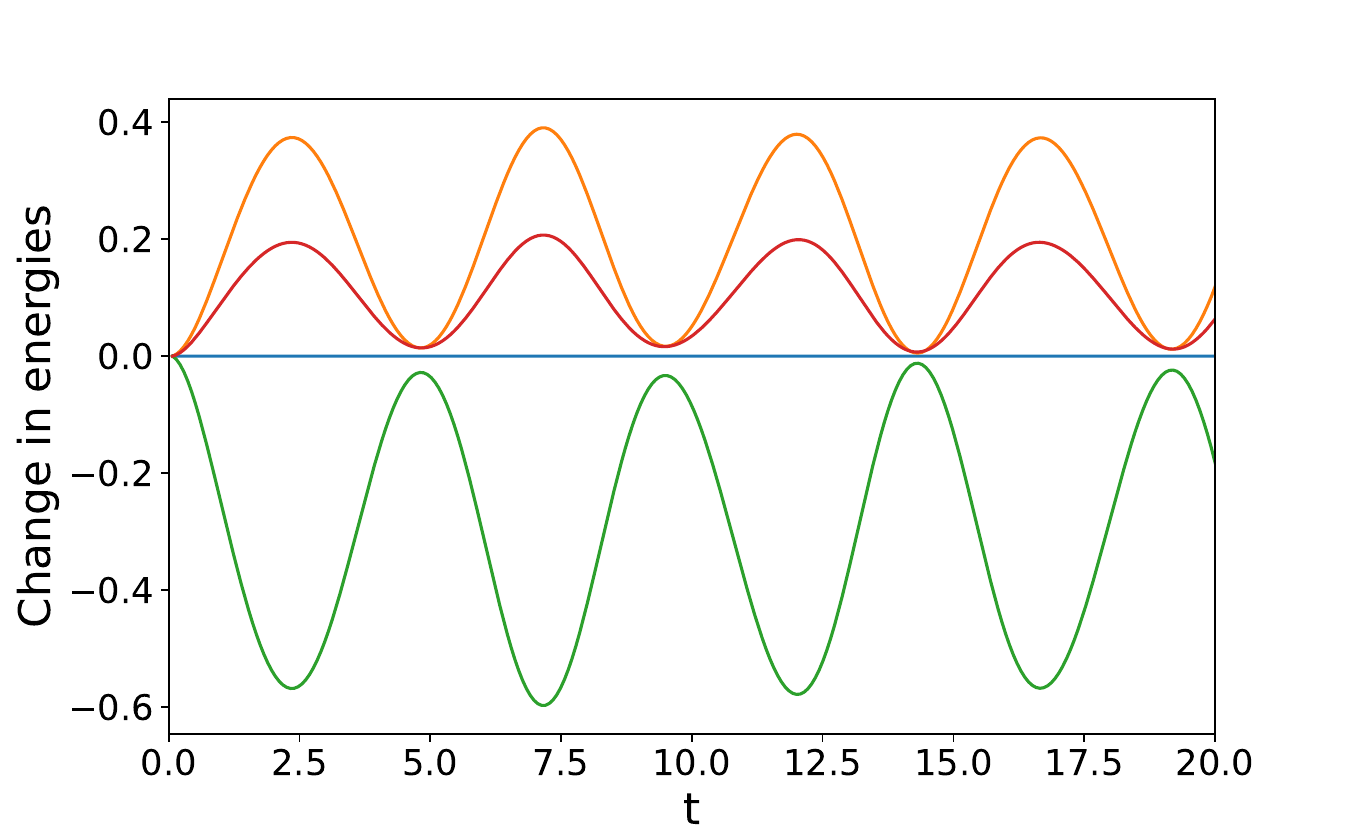}\includegraphics[width=0.5\linewidth]{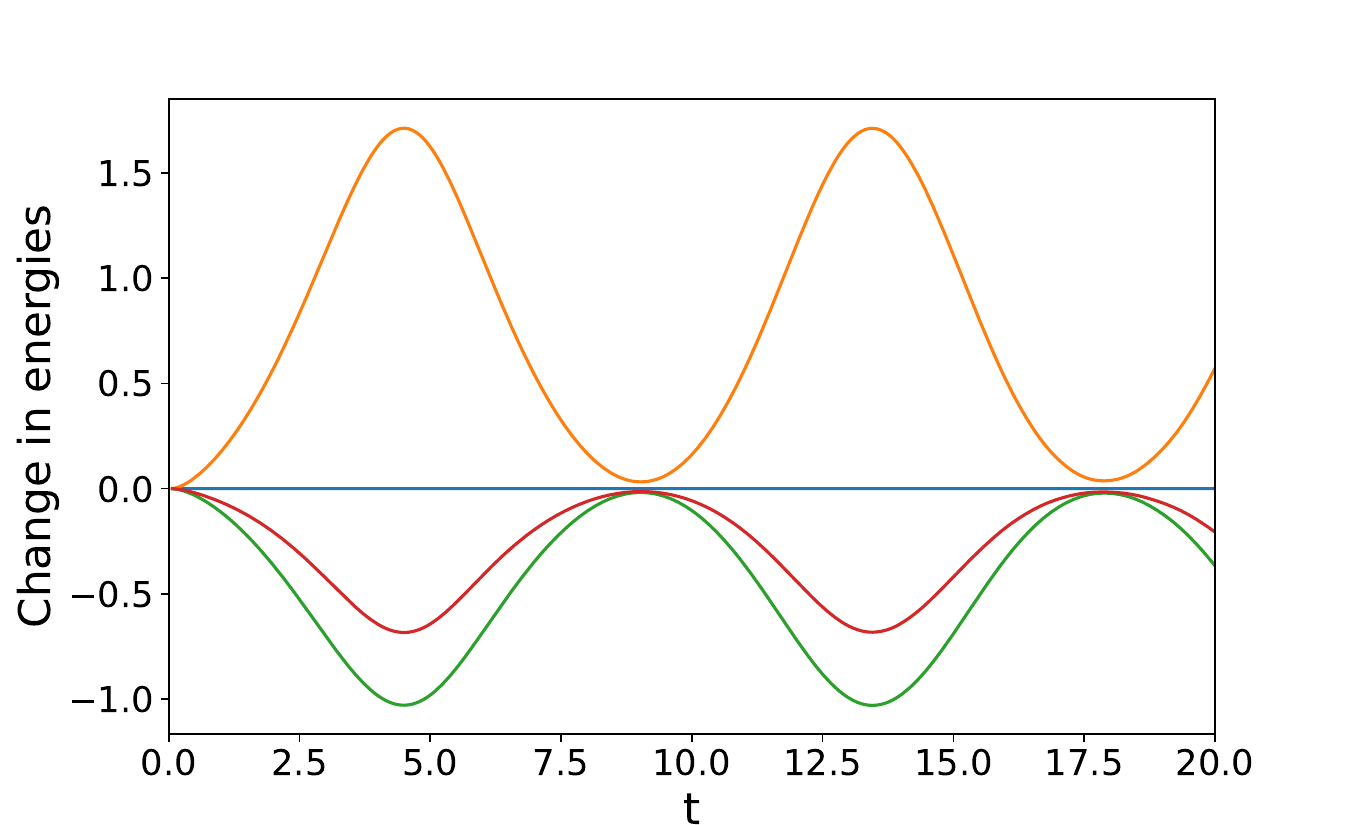}
    \includegraphics[width=0.5\linewidth]{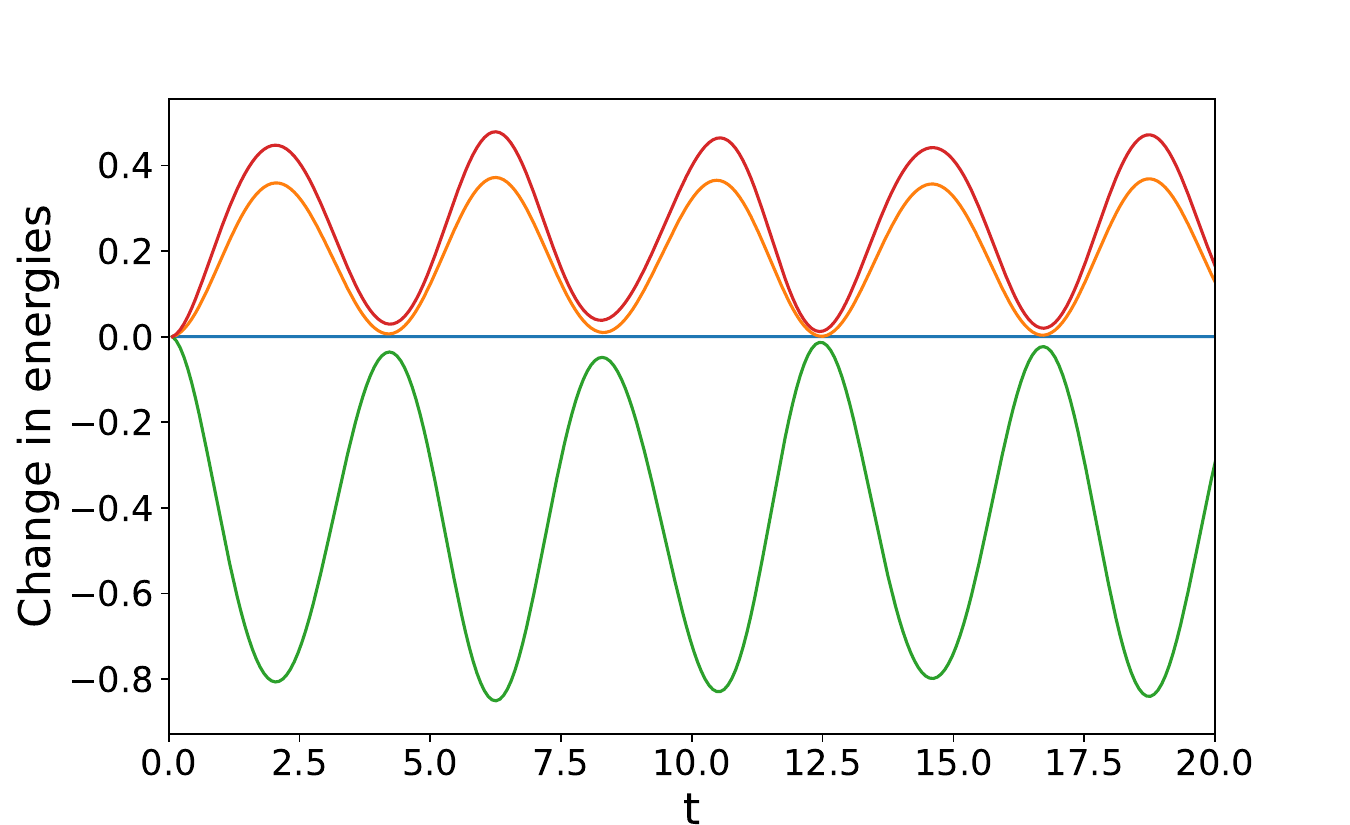}\includegraphics[width=0.5\linewidth]{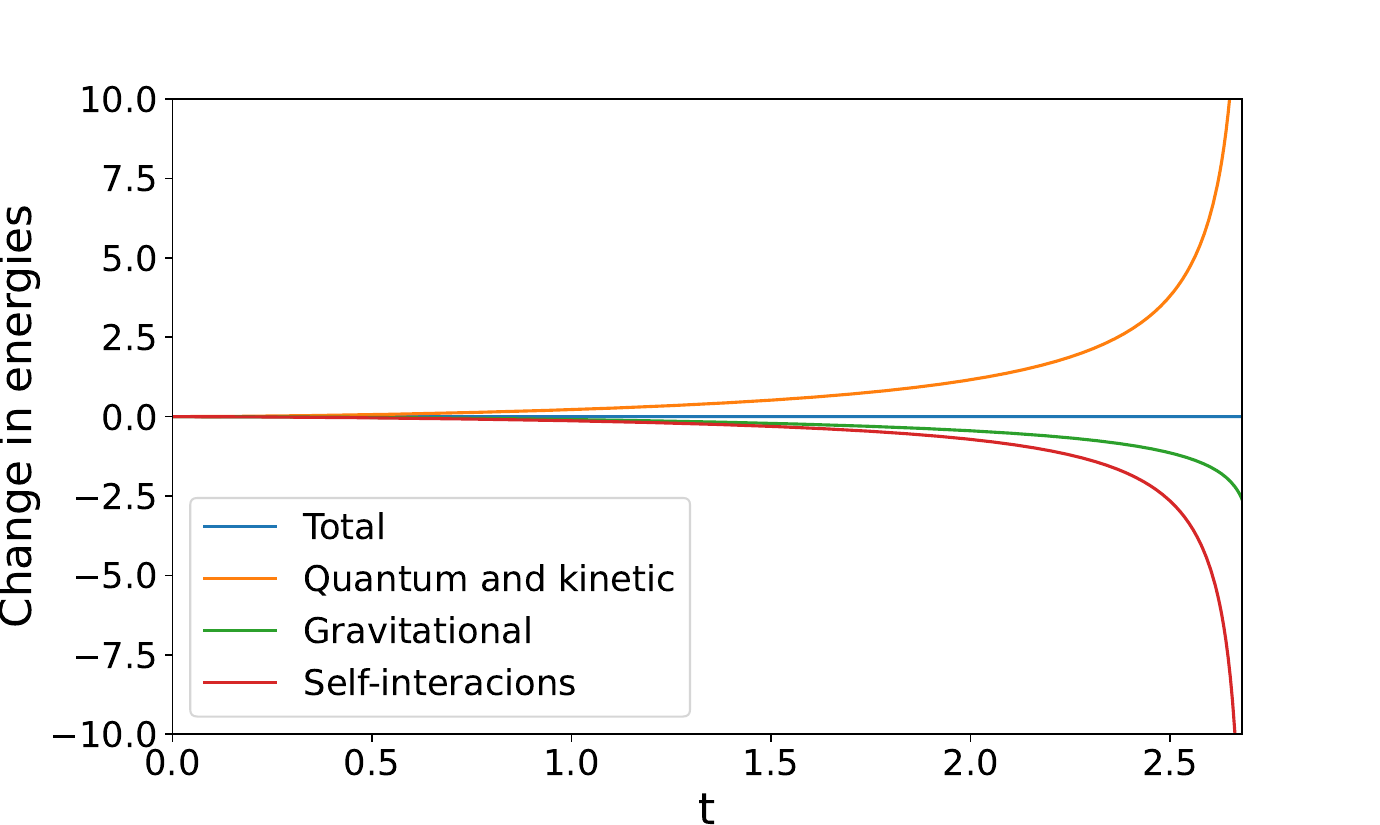}
    \caption{Soliton responses after a 1\% radial perturbation as a function of dimensionless time and $\tilde{f}_0 = 0.001$ (top) and $\tilde{f}_0 = 0.002$ (second) with $F=0.001\,M_{Pl}$ for the quartic plateau model (left) and KKLT (right). With $\tilde{f}_0 = 0.001$ both solitons are stable but the amplitude and period is larger in the KKLT case; for $\tilde{f}_0 = 0.002$ a KKLT soliton collapses. The lower panels show the energy components for the same set of simulations.}
    \label{fig:soliton_osc}
\end{figure}

\begin{figure}
    \centering
    \includegraphics[width=0.99\linewidth]{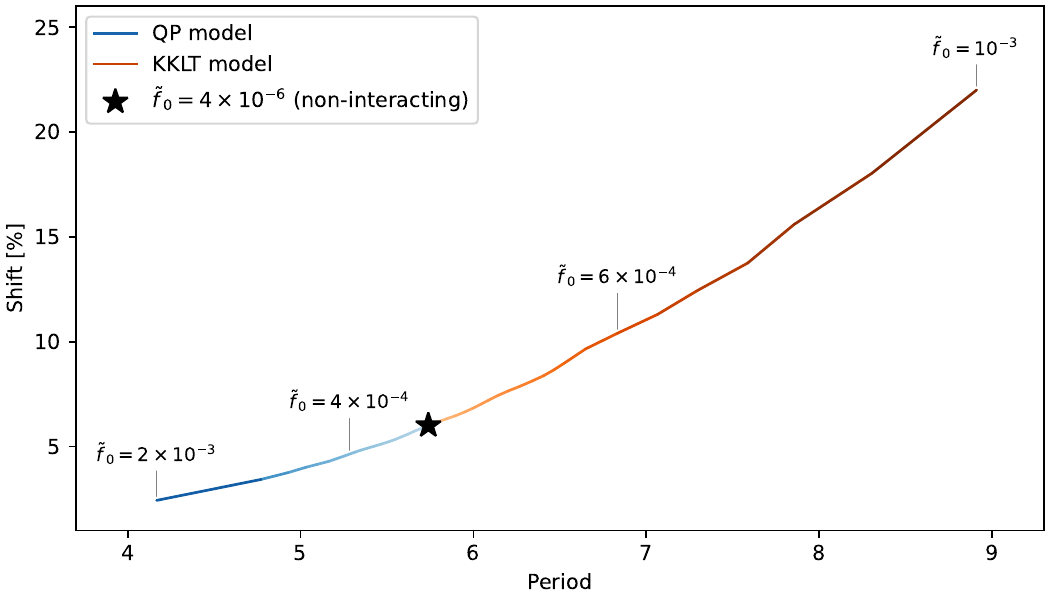}
    \caption{Response as a function of $\tilde{f}_0$ for the two models. The y-axis shows the percentage offset of the centre of the breathing oscillations of the soliton's central amplitude from its unperturbed value, after a 1\% radial perturbation. On the x-axis is the oscillation period. In both cases, darker colours correspond to larger $\tilde{f}_0$. 
    }
    \label{shift vs period}
\end{figure}

The quartic plateau model solitons are stable throughout the Newtonian regime, i.e. with $\tilde{f}_0 \lesssim 0.3$. In contrast, KKLT solitons become unstable for values of $\tilde f_0$ larger than the peak in the mass seen in Figure~\ref{KKLT masses and radii}; these results are illustrated in Figure \ref{fig:soliton_osc}, which  shows the profiles and energies of solutions for both scenarios on either side of this boundary. Finally, Figure \ref{shift vs period} shows that repulsive self-interactions tend to make solitons  more rigid; the same 1\% perturbation results in smaller maximum amplitudes and shorter periods as $\tilde f_0$ is raised. We see the opposite response with attractive self-interactions, up to the point of instability.

\section{Conclusion and Discussion}
\label{conclusion}

We have examined the formation of solitons (or ``inflaton stars'' \cite{Niemeyer:2019gab}) in the post-inflationary epoch for models with realistic self-interactions. These are necessarily present in any single-field model, given that quadratic inflation is incompatible with observations \cite{Planck:2018jri,BICEP:2021xfz}, and must therefore be accounted for as part of any detailed investigation of the post-inflationary universe. This phase of  structure formation \cite{Musoke:2019ima,Niemeyer:2019gab,Eggemeier:2020zeg,Eggemeier:2023nyu} will begin with small halos and small solitons, which are almost certainly well-described in the  Schr\"{o}dinger-Poisson limit. However, the solitons grow as structure formation continues, necessarily evolving towards the point where nonlinearities become important, without additional tuning or assumptions beyond a lengthy post-inflationary period. 

Our analysis is based on two representative potentials: the KKLT and its quartic plateau modification. Critically, the latter has a positive self-coupling, arising from lowest order correction in its Taylor expansion. Conversely, the KKLT potential generates a negative self-coupling. We see that the Newtonian approximation necessarily breaks down as solitons grow in central density. However, the onset of nonlinearities occurs earlier in the post-inflationary phase (and at smaller soliton amplitudes) for models with smaller primordial inflationary gravitational wave amplitudes. Strictly speaking, we have only shown these two specific scenarios, but the results appear likely to generalise.

Further, models with repulsive self-interactions support large, stable solitons in the nonlinear regime. Conversely, if the self-coupling aligns with gravitational forces, the solitons become unstable and will presumably fragment as the self-interactions become significant.\footnote{This is not seen in our purely radial simulations, but is the likely outcome for a generic configuration.} Critically, these results depend on the shape of the potential and not on the specific value of the spectral index, $n_s$.

Overall, our results demonstrate that the post-inflationary phase can diverge significantly from the canonical Schrödinger–Poisson description. These deviations may have important implications for the dynamics, internal structures and merger histories of inflaton halos. 

Several possible extensions of this work are clearly visible. Firstly, the impact of generic nonlinear terms on the post-inflationary dynamics needs to be understood -- both for potentials with odd terms or any cases in which higher-order terms can play a role. Secondly, growing solitons can potentially form primordial black holes \cite{Eggemeier:2021smj} and this possibility needs to be examined in the full Einstein-Klein-Gordon system to determine whether primordial black hole (PBH) formation is likely to take place. Thirdly, we need to modify the Press–Schechter formalism to quantify the growth of inflaton halos after the self-interaction effects become significant and carry out or adapt existing full cosmological simulations to understand the resulting dynamics \cite{Niemeyer:2019gab,Eggemeier:2020zeg}. Moreover, these effects will modify any stochastic gravitational wave background sourced late in the post-inflationary epoch \cite{Eggemeier:2022gyo}. The present work is thus a key step towards a full understanding of the possible dynamics of a nonlinear, post-inflationary universe,  building a framework for studying solitonic cores in inflaton halos and opening up promising avenues for future investigation.

\acknowledgments

We thank Jens Niemeyer, Emily Kendall and Óscar Rodríguez-Villalba for useful discussions. We also thank Lillian Guo and Frank Wang for providing access and guidance to the \textsf{PyUltraRound} and \textsf{PyUltraLight} codes.  We acknowledge support
from the Marsden Fund Council grant MFP-UOA2131
funded by the New Zealand Government and managed by the Royal Society Te Ap\=arangi.

\appendix

\section{Derivation of the corrections in the Poisson equation}
\label{sec: full derivation}

The stress-energy tensor of a real scalar field\footnote{The stress-energy tensor has dimensions of an energy density $[T_{\mu\nu}] = M L^{-1}T^{-2}$.} is
\begin{equation}
    T_{\mu\nu} = \frac{1}{\hbar c}\left\{\partial_{\mu}\phi\partial_{\nu}\phi + g_{\mu\nu}\left[-\frac{1}{2}g^{\alpha\beta}\partial_{\alpha}\phi\partial_{\beta}\phi - \hbar c^2V(\phi)\right]\right\}\,.
    \label{stress tens}
\end{equation}
At linear order in $\Phi$, 
\begin{eqnarray}
    G_{00} &=& R_{00}-\frac{1}{2}g_{00}R = \frac{2}{a^2}\frac{\nabla^2\Phi}{c^2} -\frac{6}{c^4}H\dot{\Phi}+\frac{3}{c^2}H^2\, , \\
    T_{00} &=&\frac{1}{\hbar c}\left\{\frac{1}{2c^2}\dot{\phi}^2 + \frac{1}{2a^2}\left(1+\frac{4\Phi}{c^2}\right)\partial_i\phi\partial^i\phi + \left(1+\frac{2\Phi}{c^2}\right)\hbar c^2V(\phi)\right\}\,.
    \label{stress tens 00}
    \end{eqnarray}
We now inject the WKB splitting and avoid fast oscillating terms. Focusing on each term individually,
\begin{equation}
      \langle\dot{\phi}^2\rangle = \frac{\hbar^3c}{2ma^3}\Big(2|\dot{\psi}|^2+\frac{2imc^2}{\hbar}\dot{\psi}\psi^*-\frac{2imc^2}{\hbar}\psi\dot{\psi}^*+\frac{2m^2c^4}{\hbar^2}|\psi|^2\Big) = \frac{m\hbar c^5}{a^3}|\psi|^2\,, 
  \end{equation}
where the second equality comes from the assumption that $\psi$ and $\Phi$ are slowly varying fields in both space and time and noticing that the last term dominates over all the others:
\begin{equation}
    \begin{aligned}
        &|\dot{\psi}| \ll \frac{mc^2}{\hbar}|\psi| \,,\\
        & c|\nabla\psi| \ll \frac{mc^2}{\hbar}|\psi| \hspace{3mm}\rightarrow\hspace{3mm} c^2|\nabla^2\psi| \ll \left(\frac{mc^2}{\hbar}\right)^2|\psi| \,,\\
        &|\dot{\Phi}/c^2| \ll \frac{mc^2}{\hbar}|\Phi/c^2|\hspace{3mm} \text{and}\\
        &|\Phi/c^2| \ll 1 \hspace{3mm} \text{(Newtonian limit)}\,.
        \label{slowly varying}
    \end{aligned}
\end{equation}
Regarding the second term we have
\begin{equation}
    \langle\partial_i\phi\partial^i\phi\rangle = \frac{\hbar^3c}{ma^3}|\nabla\psi|^2\,,
    \label{average gradient square}
\end{equation}
where we are defining the gradient of the field as $\nabla\psi \equiv \partial_i\psi = \partial^i\psi$ at first order in metric perturbations. Inserting these results in the expression for the oscillation average of the $T_{00}$ component \eqref{stress tens 00} we obtain
\begin{equation}
    T_{00} = \frac{1}{\hbar c}\left\{\frac{m\hbar c^3}{2a^3}|\psi|^2 + \frac{\hbar^3 c}{2ma^5}|\nabla\psi|^2 + \left(1+\frac{2\Phi}{c^2}\right)\hbar c^2 \langle V(\psi,\psi^*)\rangle\right\}\,,
\end{equation}
where $\langle V(\psi,\psi^*)\rangle$ implies that first we express the potential in terms of the complex field $\psi$ and its complex conjugate and, subsequently, we neglect the fast oscillating terms.\par
Being in the non-relativistic limit and accordingly to the setup \eqref{slowly varying}, we can also neglect the gradient energy and all terms containing the Newtonian potential $\Phi/c^2\ll1$. In this regime, we can also neglect the term $\dot{\Phi}$ from the Einstein tensor $G_{00}$, so that:
\begin{equation}
    \begin{aligned}
    \frac{1}{a^2}\nabla^2\Phi + \frac{3}{2}H^2 =&\hspace{1mm}4\pi G\,\frac{mc^2}{a^3}\left[\frac{|\psi|^2}{2}+\frac{a^3}{mc}\langle V(\psi,\psi*)\rangle\right]\,.
    \end{aligned}
    \label{Poisson: general}
\end{equation} 
In Poisson solvers, the first Friedmann equation $H^2=8\pi G \bar\rho/3$ is usully subtracted on both sides of the 00-the Einstein equation \cite{Baumann:cosmology}. This cancels  the $H^2$ term in the Einstein tensor $G_{00}$ exactly while the energy-momentum tensor will be written in terms of the density contrast  $\rho-\bar\rho = \bar\rho(\delta\rho-1)$. However we  neglect the expansion of the universe by setting $H=0$ and implicitly consider $|\psi|^2$ as the overdensity.

\bibliographystyle{JHEP.bst}
\bibliography{biblio.bib}

\end{document}